\documentclass[11pt]{article}
\pdfoutput=1

\PassOptionsToPackage{dvipsnames,svgnames}{xcolor}
\usepackage{jcappub}
\usepackage{orcidlink}
\usepackage{graphicx}
\usepackage{bm}
\usepackage{amsmath}
\usepackage{amssymb}
\usepackage{booktabs}
\usepackage{mathrsfs}
\usepackage{tensor}
\usepackage{bm}
\usepackage{empheq}
\usepackage{pifont}
\usepackage{slashed}
\usepackage{array}
\usepackage{hyperref}
\hypersetup{colorlinks,
  linkcolor=blue!60!black,
  citecolor=blue!50!black,
  urlcolor=cyan!60!black}
\usepackage[all]{hypcap}
\usepackage[normalem]{ulem}

\newcommand{\etal}[1]{et al.}
\newcommand{\eg}[1]{e.g.}
\newcommand{\ie}[1]{i.e.}
\newcommand{\cf}[1]{cf.}
\newcommand{\etc}[1]{etc.}

\newcommand{\com}{\;,}
\newcommand{\per}{\;.}

\definecolor{RiceBlue}{RGB}{10, 80, 158}
\newcommand{\RiceBlue}[1]{{\color{RiceBlue}#1}}

\newcommand{\dd}{\mathrm{d}}
\newcommand{\ee}{\mathrm{e}}
\newcommand{\ii}{\mathrm{i}}
\newcommand{\bvec}{{\bm \beta}}
\newcommand{\xvec}{{\mathbf{x}}}
\newcommand{\uvec}{{\mathbf{u}}}
\newcommand{\avec}{{\mathbf{a}}}
\newcommand{\jvec}{\mathbf{j}}

\newcommand{\kvec}{{\mathbf{k}}}
\newcommand{\qvec}{{\mathbf{q}}}
\newcommand{\pvec}{{\mathbf{p}}}
\newcommand{\phat}{\hat{\pvec}}

\newcommand{\vvec}{{\mathbf{v}}}
\newcommand{\wvec}{{\mathbf{w}}}
\newcommand{\Fvec}{{\mathbf{F}}}
\newcommand{\Evec}{{\mathbf{E}}}
\newcommand{\evec}{{{\bm \epsilon}}}
\newcommand{\Bvec}{{\mathbf{B}}}
\newcommand{\Svec}{{\mathbf{S}}}

\newcommand{\df}{\delta\!f}

\newcommand{\dT}{\delta T}
\newcommand{\dJ}{\delta\hspace{-0.03cm}J}
\newcommand{\qs}{{\eta}}
\newcommand{\acc}{R_V}
\newcommand{\nn}{\nonumber \\}

\newcommand{\rd}{\mathrm{d}}

\newcommand{\chinames}{departure functions }
\newcommand{\chiname}{departure function }

\newcommand{\be}[1]{\begin{equation} #1 \end{equation}}
\newcommand{\ba}[1]{\begin{align} #1 \end{align}}
\newcommand{\bes}[1]{\begin{equation}\begin{split} #1 \end{split}\end{equation}}
\newcommand{\bsa}[2]{\begin{subequations}\if\relax\detokenize{#1}\relax\else\label{#1}\fi\begin{align} #2 \end{align}\end{subequations}}

\newcommand{\fref}[1]{figure~\ref{#1}}

\newcommand{\tref}[1]{table~\ref{#1}}

\newcommand{\sref}[1]{section~\ref{#1}}
\newcommand{\Sref}[1]{Section~\ref{#1}}
\newcommand{\aref}[1]{appendix~\ref{#1}}

\newcommand{\pref}[1]{(\ref{#1})}
\newcommand{\eref}[1]{eq.~(\ref{#1})}
\newcommand{\erefs}[2]{eqs.~(\ref{#1})~and~(\ref{#2})}
\newcommand{\Eref}[1]{Eq.~(\ref{#1})}

\newcommand{\rref}[1]{ref.~\cite{#1}}
\newcommand{\rrefs}[1]{refs.~\cite{#1}}

\usepackage{ulem}

\title{\begin{center}
Electrical conductivity \\ of a charged and chiral plasma
\end{center}}

\author[a]{Balin Armstrong,}
\emailAdd{ba63@rice.edu}
\author[a]{~Andrew~J.~Long,}
\emailAdd{andrewjlong@rice.edu}
\author[b,c]{~K\'aroly Seller,}
\emailAdd{karoly.seller@uni-hamburg.de}
\author[b]{~G\"unter Sigl}
\emailAdd{guenter.sigl@desy.de}

\affiliation[a]{Department of Physics and Astronomy, Rice University, Houston, TX, 77005, U.S.A.}
\affiliation[b]{Universit\"at Hamburg, II Institut f\"ur Theoretische Physik, 22761 Hamburg, Germany}
\affiliation[c]{Institute for Theoretical Physics, ELTE E\"otv\"os Lor\'and University, 1117 Budapest, Hungary}

\abstract{
We consider a relativistic plasma consisting of massless electrons, positrons, and photons with nonzero electric charge and chirality.  
This system is relevant to studies of magnetogenesis in the primordial plasma and astrophysical plasmas in compact stars. 
An electric field $\mathbf{E}$ induces a vector current $\mathbf{j}_V = \sigma_V \, \mathbf{E}$ (Ohm's Law) and an axial-vector current $\mathbf{j}_A = \sigma_A \, \mathbf{E}$ (chiral electric separation effect).  
We calculate the static conductivities, $\sigma_V = \sigma_\mathrm{em}/(-e)$ and $\sigma_A$, as functions of the plasma temperature $T$, the vector chemical potential $\mu_V$, the axial-vector chemical potential $\mu_A$, and the electromagnetic charge $e$.  
We derive analytical expressions for $\sigma_V$ and $\sigma_A$ in the relaxation time approximation and the leading-log approximation, and we compare them with direct numerical integration.  
Neglecting to account for the charged plasma's bulk acceleration in the electric field, would lead to a qualitatively different conclusion concerning how $\sigma_V$ depends on $\mu_V$.
}

\numberwithin{equation}{section}
\begin{document}

\maketitle

\keywords{chirality, magnetogenesis}

\section{Introduction}
\label{sec:intro}
A hot, relativistic plasma of nearly massless charged fermions coupled to an Abelian gauge field is among the simplest many-body systems that Nature realizes. 
Such systems describe electromagnetic plasmas in the early Universe and share important transport characteristics with degenerate matter in neutron star cores \cite{Heiselberg:1993cr,Shovkovy:2002kv} and the non-Abelian quark-gluon plasma produced in relativistic heavy-ion collisions \cite{Blaizot:2001nr,Liao:2014ava}. 
Two properties make this plasma richer than a neutral thermal bath: it may carry a net electric charge, parametrized by a vector chemical potential $\mu_V$, and it may possess an imbalance between left- and right-handed species, parametrized by an axial chemical potential $\mu_A$.
The axial imbalance is conserved under the gauge interactions, which can not flip the chirality of a massless fermion. 
This chiral asymmetry can have a strong influence on the plasma's dynamics, since it is sourced by the Abelian anomaly \cite{Joyce:1997uy}, it feeds back on the magnetic field through the chiral magnetic effect \cite{Vilenkin:1980fu}, and it opens an instability in chiral magnetohydrodynamics \cite{Boyarsky:2011uy,Boyarsky:2015faa,Rogachevskii:2017uyc}. 
Magnetic fields generated at a cosmological phase transition survive to the present only on those scales that escape resistive dissipation \cite{Durrer:2013pga}, and the magnetohydrodynamic turbulence accompanying their evolution sources a stochastic gravitational wave background that may lie within reach of planned detectors \cite{Caprini:2018mtu,RoperPol:2019wvy}.
Both predictions rest on how efficiently the plasma conducts electric current, and therefore on a transport coefficient that must be computed from the microscopic theory.
The calculations available in the literature are accurate but narrow, assuming a plasma that is either neutral and chirally symmetric or else only slightly imbalanced, $\mu_V, \mu_A \ll T$.
Here we lift that restriction, evaluating the conductivities of a massless QED plasma at arbitrary $\mu_V$ and $\mu_A$.

Our quantities of interest are the static conductivities.
An applied electric field $\Evec$ drives both a vector current and an axial-vector current, and in linear response, the constitutive relations $\jvec_V = \sigma_V \Evec$ and $\jvec_A = \sigma_A \Evec$ define the vector and axial conductivities.
The first is Ohm's law, and $\sigma_V$ is the familiar electrical conductivity; the second is the chiral electric separation effect, in which an electric field separates chirality rather than charge \cite{Huang:2013iia,Jiang:2014ura}.
Like the other transport coefficients of relativistic hydrodynamics, such as the shear and bulk viscosities and the conserved-charge diffusion coefficients, they connect microscopic interactions to macroscopic dynamics through linear response \cite{Kovtun:2012rj}, and they may in principle be computed from first principles using thermal field theory (see, \eg{}, \rref{Bellac:2011kqa}).
In practice the calculation is organized far more simply in semi-classical language, as a Boltzmann equation for one-particle distribution functions, and for a weakly coupled theory nothing is lost by doing so.
The equivalence of the two descriptions at leading order was established first in scalar theories \cite{Calzetta:1986cq,Jeon:1994if} and then extended to gauge theories \cite{ValleBasagoiti:2002ir,Aarts:2002tn}, and the complete leading-order QED conductivity 
has since been recovered both by direct resummation \cite{Gagnon:2006hi} and from the three-particle-irreducible effective action \cite{Carrington:2007ea}, each in agreement with the kinetic result of \rref{Arnold:2003zc}.
Since the plasmas we have in mind are weakly coupled, we follow the kinetic route.


What is known about the conductivities of such a plasma rests on a small number of closely related calculations, five of which we draw upon throughout this paper.
Arnold, Moore, and Yaffe obtained the leading-log shear viscosity, electrical conductivity, and flavor diffusion constants in \rref{Arnold:2000dr} (AMY1), and a complete leading-order evaluation of the same quantities in \rref{Arnold:2003zc} (AMY2), in which the Coulomb logarithm is resummed by dressing soft gauge-boson exchange with the hard-thermal-loop (HTL) self-energy.
Applied to cosmology, the same physics gives the electrical conductivity of the early Universe \cite{Ahonen:1996nq,Baym:1997gq}, where Debye and dynamical screening together render it finite at $\sigma \sim T / [\alpha \ln(1/\alpha)]$, and this is the parametric form that our numerical results reproduce at $\mu_V = \mu_A = 0$.
At the opposite extreme, Heiselberg and Pethick \cite{Heiselberg:1993cr} (HP) treated the strongly degenerate regime $T \ll \mu$, in which dynamic screening of the transverse interaction qualitatively alters both the magnitude of the conductivity and its temperature dependence.
A large vector chemical potential may seem pathological in a cosmological setting, since it describes a charged plasma, but in that limit the electrical conductivity is not independent of the thermal conductivity of a system whose mobile carriers are like-charged fermions \cite{Davison:2015taa}, which is the quantity that sets neutron star cooling timescales \cite{Shovkovy:2002kv,Shternin:2006uq}.
Between these two limits, the literature is sparse, and what exists is restricted to small imbalance: Huang and Liao \cite{Huang:2013iia} (HL) derived the chiral electric separation effect at leading-log order, and Rybalka, Gorbar, and Shovkovy \cite{Rybalka:2018uzh} (RGS) obtained both conductivities in the relaxation time approximation, each working to leading order in $\mu_i / T$.
We adopt AMY's framework throughout: the linearized Boltzmann equation for the departure from equilibrium, its variational (Galerkin) solution in a truncated basis of trial functions, which bounds the conductivity from below, and the HTL prescription for the infrared-sensitive exchange.
What we change is their restriction to temperatures far above any chemical potential, as we solve the linearized Boltzmann equation numerically at arbitrary vector and axial chemical potentials. 
Our leading-log expression reduces to AMY1's in the appropriate limit, and we validate the numerical solution against two independent analytic limits, the relaxation time approximation and the leading-log approximation, whose small-$\mu$ forms were obtained previously by RGS and HL, respectively.
In both cases we find that an acceleration term has been overlooked: an electric field exerts a net force on any plasma carrying vector charge, so enforcing the Landau-frame condition contributes a term proportional to the vector charge density, which vanishes for a neutral plasma but changes the conductivity of a charged one.

This paper is structured as follows.
\Sref{sec:hydro} gives an overview of the hydrodynamic equations governing the QED plasma. 
\Sref{sec:kinetic} introduces the hydrodynamic description using one-particle phase space distribution functions and defines the matching conditions for the hydrodynamic variables.
In \sref{sec:conductivities} we express the conductivities in the Landau frame and derive the Boltzmann equation for a charged and chiral plasma, paying particular attention to the nonzero acceleration of the charged plasma.  
The generic Boltzmann equation derived here is then solved in the subsequent sections with various collision operators.
In \sref{sec:relax} the relaxation time approximation is used to derive analytic formulae for the vector and axial-vector conductivities at finite chemical potentials.
In particular, the limiting behavior at large chemical potential is discussed in detail.
Next, in \sref{sec:leading_log} we follow AMY and derive the generalization of their Boltzmann equation for non-zero chemical potentials, constrained to the Landau frame. 
In our leading-log result for the conductivity, we highlight the additional terms that a non-zero charge density induces and compare them to earlier results in the literature.
Finally, in \sref{sec:numerical} we present the numerical results along with the analytical approximations for comparison. 
The appendices discuss the form of the HTL-improved collision operator and the numerical methods required for solving the Boltzmann equation.

\section{Hydrodynamic equations}
\label{sec:hydro}

In this section we present the covariant continuity equations for a charged and chiral plasma.  
We discuss the freedom to choose a hydrodynamic frame, and identify the currents that remain invariant under a change of frame.  
For additional details, see \rref{Kovtun:2012rj}. 

\paragraph{Currents and conservation laws.}
The charged and chiral electron-positron plasma is described by three dynamical currents: the vector charge current density $J_V^\mu(x)$, the axial vector charge current density $J_A^\mu(x)$, and the fluid energy-momentum current density $T^{\mu\nu}(x)$.  
They obey the Lorentz-covariant continuity equations 
\bsa{eq:continuity_eqns}{
	\partial_\mu J_V^\mu & = 0 \\ 
	\partial_\mu J_A^\mu & = - 2 \frac{\alpha}{4\pi} F_{\mu\nu} \tilde{F}^{\mu\nu} \\ 
	\partial_\mu T^{\mu\nu} & = \tensor{F}{^\nu_\sigma} J_\mathrm{em}^\sigma 
	\per
}
Here $\eta_{\mu\nu} = \mathrm{diag}(+1,-1,-1,-1)$ is the Minkowski metric, $\alpha = e^2/4\pi \approx 1/137$ is the fine structure constant, $F_{\mu\nu}(x)$ is the electromagnetic field strength tensor, $\tilde{F}^{\mu\nu} = \tfrac{1}{2} \epsilon^{\mu\nu\rho\sigma} F_{\rho\sigma}$ is the dual electromagnetic tensor (with $\epsilon^{0123} = +1$), and $J_\mathrm{em}^\mu = - e J_V^\mu$ is the electromagnetic current density.  
By treating the electron/positron as massless, the only contribution to $\partial_\mu J_A^\mu$ is the Adler-Bell-Jackiw anomaly. 

\paragraph{Tensor decomposition.}  
In general, a Lorentz-covariant tensor may be decomposed with the aid of a time-like vector.
Let $u^\mu(x)$ be a time-like vector field, normalized as $u(x)\cdot u(x) = 1$.  
The dynamical currents and electromagnetic field strength are decomposed as 
\bsa{eq:fr_decomp}{
	J_V^\mu & = n_V \, u^\mu + j_V^\mu \\ 
	J_A^\mu & = n_A \, u^\mu + j_A^\mu \\ 
	T^{\mu\nu} & = \mathcal{E} \, u^\mu u^\nu - \mathcal{P} \,\Delta^{\mu\nu} + \bigl( q^\mu u^\nu + q^\nu u^\mu \bigr) + t^{\mu\nu} \\ 
	F^{\mu\nu} & = \bigl( E^\mu u^\nu - E^\nu u^\mu \bigr) +\epsilon^{\mu\nu\rho\sigma} u_{\rho} B_{\sigma} 
	\com
}
where $\Delta^{\mu\nu}(x) \equiv \eta^{\mu\nu} - u^\mu u^\nu$ is the transverse projector. 
The various component fields are defined with respect to the chosen $u^\mu(x)$; they can be extracted as $n_V = u_\mu J_V^\mu$, $j_V^\mu = \tensor{\Delta}{^\mu_\nu} J_V^\nu$, $\mathcal{E} = u_\mu T^{\mu\nu} u_\nu$, $\mathcal{P} = - \tfrac{1}{3} \Delta_{\mu\nu} T^{\mu\nu}$, $q^\mu = \tensor{\Delta}{^\mu_\rho} T^{\rho\sigma} u_\sigma$, $E^\mu = F^{\mu\nu} u_\nu$, $B^\mu = \tilde{F}^{\mu\nu} u_\nu$, and $t^{\mu\nu}$ is the transverse and traceless part of the fluid energy momentum tensor.  
An observer whose 4-velocity $U^\mu(\tau)$ coincides with $u^\mu(x)$ on the worldline $x^\mu = X^\mu(\tau)$ would measure $n_V$ to be the local charge density, $\mathcal{E}$ to be the local energy density, $\mathcal{P}$ to be the local pressure, $\mathcal{H} = \mathcal{E} + \mathcal{P}$ to be the local enthalpy, $q^\mu$ to be the local energy flux, and so on.

\paragraph{Hydrodynamic frame freedom.} 
Different choices of $u^\mu(x)$ correspond to different hydrodynamic frames. 
A hydrodynamic frame is a prescription for assigning $u^\mu(x)$, $T(x)$, $\mu_V(x)$, and $\mu_A(x)$ to a given near-equilibrium state.
These fields specify the local equilibrium part of the state, with the remainder assigned to non-equilibrium corrections. 
In general, the unit-norm, time-like vector field may be written as $u^\mu = (\gamma \, , \, \gamma \uvec)$ where $\uvec(\xvec,t)$ is a 3-vector field with $|\uvec(\xvec,t)| < 1$ and where $\gamma = 1 / \sqrt{1 - |\uvec|^2}$.  
The tensor decomposition is defined with respect to a choice of $\uvec(\xvec,t)$, which entails specifying $3$ conditions at each point in spacetime.  
One can either write down an explicit expression for $\uvec$ or write down a constraint that implicitly determines $\uvec$.  
It is appealing to associate $u^\mu(x)$ with the local 4-velocity of the fluid, since this association would allow us to interpret, for instance, $\mathcal{E}(x)$ as the energy density measured by an observer who is at rest relative to the fluid. 
However, a charged and chiral plasma has three tensors $J_V^\mu$, $J_A^\mu$, and $T^{\mu\nu}$ that can each be used to define a time-like fluid velocity, and they offer three choices for $u^\mu(x)$. 
In what follows, we first discuss hydrodynamic frame transformations and invariant quantities, and then we choose to work in the Landau frame, which is defined using the energy-momentum tensor's time-like vector field.  

\paragraph{Hydrodynamic frame transformation.}
An inertial frame specifies spacetime coordinates; under a Lorentz transformation the coordinates and tensor components transform together. 
Under a hydrodynamic frame transformation, however, we hold the coordinates and the tensors $J_V^\mu$, $J_A^\mu$, $T^{\mu\nu}$, and $F^{\mu\nu}$ fixed, but change the hydrodynamic fields by \cite{Kovtun:2012rj} 
\begin{equation}
\label{eq:hydro_redefs}
    (u^\mu,T,\mu_V,\mu_A) \mapsto
    (u^\mu+\xi^\mu,T+\tau,\mu_V+\lambda_V,\mu_A+\lambda_A) \com
\end{equation}
for small shifts. 
Normalization of the new reference 4-velocity requires ${u\cdot\xi=0}$ at linear order.
The scalar shifts redistribute contributions between the equilibrium densities and their corrections, while the vector shifts induce \cite{Kovtun:2012rj} 
\begin{equation}
\label{eq:shifts}
    j_V^\mu \mapsto j_V^\mu - n_V \xi^\mu \com \qquad 
    j_A^\mu \mapsto j_A^\mu - n_A \xi^\mu \com \qquad \text{and} \qquad 
    q^\mu \mapsto q^\mu - \mathcal{H} \xi^\mu \com
\end{equation}
and leave the other component fields invariant.  
The coefficients multiplying $\xi^\mu$ are evaluated at zeroth order, so that shifts in $n_V$, $n_A$, or $\mathcal{H} = \mathcal{E} + \mathcal{P}$ themselves enter only at second order. 

\paragraph{Invariants and the incoherent current.}
\Eref{eq:shifts} makes it clear that the transverse charge fluxes, $j_V^\mu$ and $j_A^\mu$, are not generally invariant under changes in the hydrodynamic frame.
As such, they cannot be directly used to define an intrinsic, frame-independent property of a fluid.
However, the changes in \eref{eq:shifts} cancel in the combinations \cite{Kovtun:2012rj}
\begin{equation}\label{eq:inv}
    \mathcal{J}_V^\mu = j_V^\mu - \frac{n_V}{\mathcal H} q^\mu
    \qquad \text{and} \qquad 
    \mathcal{J}_A^\mu = j_A^\mu - \frac{n_A}{\mathcal H} q^\mu 
    \com
\end{equation}
which are invariant under hydrodynamic frame transformations through first order, \ie{}, $\mathcal J^\mu_a \mapsto \mathcal J_a^\mu$. 
We call these combinations \emph{incoherent currents}, because to linear order in the equilibrium rest frame, their spatial components coincide with the similarly named momentum-orthogonal\footnote{Momentum-orthogonality here means that uniformly boosting the ideal equilibrium state generates no incoherent current to linear order in the boost velocity.
For more details, see Ref.~\cite{Davison:2015taa}.}
currents of Ref.~\cite{Davison:2015taa}.
The subtraction cancels the charge current carried by the bulk fluid velocity at linear order.
The electromagnetic current is $\mathcal J_\mathrm{em}^\mu=-e\mathcal J_V^\mu$, where the electric charge density is $n_\mathrm{em} = -e n_V$.
We will now discuss how the incoherent currents $\mathcal{J}_a^\mu$ allow for a frame-invariant (to linear order in perturbations) definition of conductivity via constitutive relations written for $\mathcal{J}_a^\mu$ instead of the hydrodynamic-frame-dependent transverse charge flux $j_a^\mu$. 

\paragraph{Constitutive relations.}
The dynamical currents are assumed to obey a set of constitutive relations.  
We assume linear constitutive relations, retaining terms of at most first order in derivatives and the external field.  
The linear constitutive relations are expected to provide a good approximation provided that gradients and external fields are not too large.
In the homogeneous electric response considered here, we define the intrinsic conductivities through 
\begin{equation}
\label{eq:intr}
    \mathcal{J}_V^\mu = \sigma_V E^\mu 
    \qquad \text{and} \qquad 
    \mathcal{J}_A^\mu = \sigma_A E^\mu 
    \per
\end{equation}
Changes in the electric 4-vector $E^\mu=F^{\mu\nu}u_\nu$ upon hydrodynamic-frame shifts are at a sub-leading order, specifically $F^{\mu\nu}\xi_\nu$ in this setup (see \eref{eq:hydro_redefs}), since both the field strength and $\xi$ are considered small.
Thus \eref{eq:intr} is a hydrodynamic-frame-independent equation at linear order in perturbations about equilibrium, and the $\sigma_a$ defined by it is a similarly frame-independent property of the fluid.

\paragraph{Landau frame.}  
Although we are primarily interested in studying charged and chiral plasmas, we will also consider systems in which the plasma is not charged ($\mu_V = 0$) or not chiral ($\mu_A = 0$).  
For these edge cases, the associated currents $J_V^\mu(x)$ or $J_A^\mu(x)$ are not time-like, and they cannot be used to specify $u^\mu(x)$.  
Thus it is appealing to choose $u^\mu$ using the energy-momentum tensor, which always has a time-like component.  
The convention adopted by Landau \& Lifshitz \cite{LandauLifshitzFluids} is to choose $u^\mu(x)$ such that the energy flux vanishes 
\begin{subequations}\label{eq:fr_landau}
\ba{
	q_L^\mu(x) = 0 
	\qquad \Leftrightarrow \qquad 
	u^\mu(x) = u_L^\mu(x)
	\qquad \text{(Landau constraint)} 
	\per
}
The Landau frame defines the 4-velocity of the fluid to be $u_L^\mu(x)$, and one can say that an observer who is at rest relative to the fluid measures no energy flux (nor momentum density).  
The Landau constraint can be expressed as an eigenvalue problem,
\bes{
	\tensor{T}{^\mu_\nu} \, u_L^\nu = \mathcal{E}_L \, u_L^\mu 
	\qquad \text{(Landau constraint)} 
	\com
}
\end{subequations}
which reveals that $u_L^\mu$ is the time-like eigenvector of $\tensor{T}{^\mu_\nu}$ with eigenvalue $\mathcal{E}_L$.    
The Landau frame is particularly useful for our discussion on conductivities: here the incoherent current is equal to the transverse charge flux, $\mathcal{J}^\mu_{L,a} = j^\mu_{L,a}$.
This shows that the incoherent current was constructed to always subtract the bulk momentum of the fluid, if it existed in the particular choice of frame. 
Henceforth, we adopt the Landau frame, and drop the ``$L$'' subscripts.

\section{Kinetic theory}
\label{sec:kinetic}

In this section, we discuss kinetic theory for the electron/positron plasma and introduce the one-particle phase space distribution functions and their Boltzmann equations.  
We employ linear response theory to study a homogeneous system with an external electric field, and we highlight how the charged plasma's bulk acceleration must not be overlooked. 

\paragraph{Kinetic theory.}
Kinetic theory introduces a microscopic description of the charged and chiral plasma, and it offers a framework for calculating the dynamical currents.  
Let $f^s(\xvec,\pvec,t)$ denote the one-particle phase space distribution function for species $s \in \{ e_R, \bar{e}_R, e_L, \bar{e}_L, \gamma \}$.  
The dynamical currents may be calculated as 
\bsa{eq:JV_JA_T_from_f}{
	J_V^\mu & = \sum_s g^s q_V^s \! \int \! \! \frac{\dd^3 \pvec}{(2\pi)^3} \, \frac{p^\mu}{E_\pvec^s} \, f^s(\xvec,\pvec,t) \label{eq:JV_from_f} \\ 
	J_A^\mu & = \sum_s g^s q_A^s \! \int \! \! \frac{\dd^3 \pvec}{(2\pi)^3} \, \frac{p^\mu}{E_\pvec^s} \, f^s(\xvec,\pvec,t) \label{eq:JA_from_f} \\ 
	T^{\mu\nu} & = \sum_s g^s \!\int \! \! \frac{\dd^3\pvec}{(2\pi)^3} \, \frac{p^\mu p^\nu}{E_\pvec^s} \, f^s(\xvec,\pvec,t) \label{eq:T_from_f} 
	\com
}
where $p^\mu = (E_\pvec^s,\pvec)$ and $E_\pvec^s = |\pvec|$.  
The Landau frame constraint \pref{eq:fr_landau} is now expressed as 
\bes{\label{eq:Landau_for_f}
	\sum_s g^s \! \int \! \! \frac{\dd^3\pvec}{(2\pi)^3} \, \frac{(u \cdot p)}{E_\pvec^s} \, \tensor{\Delta}{^\mu_\nu} p^\nu \, f^s(\xvec,\pvec,t) & = 
	0 
	\per
}
This equation must be solved to determine the Landau-frame 4-velocity $u^\mu(x)$.
For the electron/positron plasma, the five particle species and their charges are enumerated as follows: 
\ba{\label{eq:charges}
\begin{array}{c|c|c|c|c|c}
\toprule 
s & q_V^s & q_A^s & h^s & g^s & \qs^s \\
\midrule
e_R & +1 & +1 & +1/2 & 1 & -1\\
\bar{e}_R & -1 & -1 & -1/2 & 1 & -1 \\
e_L & +1 & -1 & -1/2 & 1 & -1 \\
\bar{e}_L & -1 & +1 & +1/2 & 1 & -1 \\
\gamma & 0 & 0 & \pm 1 & 2 & +1 \\ 
\bottomrule
\end{array}
}
For each of the five particle species $s \in \{ e_R, \bar{e}_R, e_L, \bar{e}_L, \gamma \}$ we show the vector charge $q_V^s$, the axial vector charge $q_A^s$, the helicity $h^s$, the d.o.f. weight $g^s$ that counts internal degrees of freedom, and the quantum statistics $\qs^s$.  
Electric charge is $q_\mathrm{em}^s = - e q_V^s$.  
The photon $\gamma$ has two polarization modes (\ie{}, helicity $h^\gamma = \pm \hbar$), but all of the observables that we calculate will involve a sum over the photon spin, which is captured by the weight $g^\gamma = 2$. 
Since the fermions are massless, helicity and chirality coincide.  
So, for example, the helicity operator $\Svec \cdot \phat$ has eigenvalue $+\hbar/2$ in the one-particle state containing an $e_R$, and we can say that the right-chiral electron has positive helicity.  

\paragraph{Parametrization.}
Without loss of generality, we can write the distribution functions as 
\ba{\label{eq:f_param}
	f^s = \bar{f}^s + \df^s 
	\qquad \text{where} \qquad 
	\bar{f}^s = \frac{1}{\ee^{(p \cdot u - \mu^s) / T} - \qs^s}
	\per
}
For electrons/positrons (\ie{}, $s \in \{ e_R, \bar{e}_R, e_L, \bar{e}_L \}$) we can write $\mu^s = q_V^s \mu_V + q_A^s \mu_A$ and $\qs^s = -1$.  
For photons (\ie{}, $s \in \{ \gamma \}$) we can write $\mu^s = 0$ and $\qs^s = +1$, since photon-number-changing reactions are in equilibrium.  
For the neutral plasma, $\df^s = 0$ for $s \in \{ \gamma \}$, but for the charged plasma it becomes nonzero. 
Quantities that are linear in $f^s$ inherit this parametrization; \eg{}, $n_V = \bar{n}_V + \delta n_V$ and $\mathcal{E} = \bar{\mathcal{E}} + \delta\mathcal{E}$.  
Since $f^s$ is independent of the hydrodynamic frame, shifting the fields in $\bar f^s$ shifts $\df^s$ by an equal and opposite amount. 
Since $\bar{f}^s$ has the form of a Bose-Einstein or Fermi-Dirac distribution, this parametrization is particularly useful for systems near kinetic equilibrium. 

\paragraph{Hydrodynamic matching.}
The parametrization introduces three 4-scalar fields, which are the temperature $T(x)$, the vector chemical potential $\mu_V(x)$, and the axial vector chemical potential $\mu_A(x)$.  
For a specified $u^\mu$, we determine these fields by matching the equilibrium energy and charge densities to the corresponding densities of the full state. 
We define these quantities such that they satisfy the conditions 
\ba{\label{eq:dJV_dJA_dT_constraints}
	u_{\mu} \, \dJ_V^\mu = 0 
	\com\quad
	u_{\mu} \, \dJ_A^\mu = 0 
	\com\quad \text{and} \quad 
	u_{\mu} u_{\nu} \, \dT^{\mu\nu} = 0 
	\per
}
It follows that the vector charge density, axial vector charge density, and energy density are 
\bsa{eq:nV_nA_Ecal_bar}{
	n_V & = \bar{n}_V = \tfrac{1}{3\pi^2} \mu_V^3 + \tfrac{1}{\pi^2} \mu_V \mu_A^2 + \tfrac{1}{3} \mu_V T^2 \label{eq:NVb_def} \\ 
	n_A & = \bar{n}_A = \tfrac{1}{3\pi^2} \mu_A^3 + \tfrac{1}{\pi^2} \mu_A \mu_V^2 + \tfrac{1}{3} \mu_A T^2 \label{eq:NAb_def} \\ 
	\mathcal{E} & = \bar{\mathcal{E}} = \tfrac{\pi^2}{30} \tfrac{11}{2} T^4 + \tfrac{1}{2} (\mu_V^2 + \mu_A^2) T^2 + \tfrac{1}{4\pi^2} (\mu_V^4 + 6 \mu_V^2 \mu_A^2 + \mu_A^4) \label{eq:Eb_def} 
	\com
}
the pressure is $\mathcal{P} = \bar{\mathcal{P}} = \tfrac{1}{3} \bar{\mathcal{E}}$, and the enthalpy is $\mathcal{H} = \bar{\mathcal{H}} = \tfrac{4}{3} \bar{\mathcal{E}}$.  
In other words, the perturbations $\df^s$ carry no charge nor energy density in the local rest frame defined by $u^\mu$.
Three further conditions are needed to fix $u^\mu$, which we will now discuss.  
The parametrization has $\bar{q}^\mu(x) = 0$ identically, so the Landau frame condition becomes a constraint on $\delta q^\mu$.  
The full set of constraints is given by 
\bsa{eq:df_constraints}{
	\sum_s g^s q_V^s \! \int \! \! \frac{\dd^3\pvec}{(2\pi)^3} \, \frac{(u \cdot  p)}{E_\pvec^s} \, \df^s
	& = 0 
	\qquad \text{(vector charge density)}
	\\ 
	\sum_s g^s q_A^s \! \int \! \! \frac{\dd^3\pvec}{(2\pi)^3} \, \frac{(u\cdot p)}{E_\pvec^s} \, \df^s
	& = 0 
	\qquad \text{(axial vector charge density)}
	\\ 
	\sum_s g^s \! \int \! \! \frac{\dd^3\pvec}{(2\pi)^3} \, \frac{(u\cdot p)^2}{E_\pvec^s} \, \df^s 
	& = 0
	\qquad \text{(energy density)}
	\\
	\sum_s g^s \! \int \! \! \frac{\dd^3\pvec}{(2\pi)^3} \, \frac{(u\cdot p)}{E_\pvec^s} \, \tensor{\Delta}{^\mu_\nu} p^\nu \, \df^s 
	& = 0 
	\qquad \text{(Landau frame)}
	\per
}
These equations must be solved for the hydrodynamic variables $T$, $\mu_V$, $\mu_A$, and $u^\mu$.

\paragraph{Boltzmann equation.}
The evolution of $f^s$ is governed by the Boltzmann equation:  
\ba{\label{eq:Boltz_eqn_general} 
	\biggl[ \frac{\partial}{\partial t} + \vvec_\pvec^s \cdot \frac{\partial}{\partial \xvec} + \Fvec_\mathrm{ext}^s \cdot \frac{\partial}{\partial \pvec} \biggr] f^s(\pvec, \xvec, t) = - (Cf)^s(\pvec, \xvec, t) 
	\com
}
where $\vvec_\pvec^s = \pvec / E_\pvec^s = \phat$ since $E_\pvec^s = |\pvec|$, where $\Fvec_\mathrm{ext}^s(\xvec, t)$ accounts for external forces, and where the collision operator is denoted by $(Cf)^s(\pvec, \xvec, t)$ and given by \eref{eq:collision_operator}.  

\paragraph{Simplifying assumptions.}
We make the following simplifying assumptions:
\begin{itemize}
	\item  \textbf{Homogeneity.}  We assume that there exists an inertial frame in which the system is homogeneous (but not necessarily static).  When the spacetime coordinates are written as $x^\mu = (t, \xvec)$, homogeneity implies that the distribution functions are independent of the coordinate 3-vector $\xvec$.  The Landau-frame 4-velocity $u^\mu$ is thus also homogeneous.  
	\item  \textbf{Background fields.}  We assume that the magnetic field vanishes in the homogeneous frame, and that the electric field is constant in this frame.  Together these conditions are expressed as $\Bvec(\xvec,t) = {\bm 0}$ and $\Evec(\xvec,t) = \evec$, which imply $B^\mu(x) = (0, - \uvec \times \evec)$ and $E^\mu(x) = (\gamma \uvec \cdot \evec, \gamma \evec)$.  It follows that $F_{\mu\nu} \tilde{F}^{\mu\nu} = - 4 \Evec \cdot \Bvec = 0$ and $\partial_\mu J_A^\mu = 0$.  
	\item  \textbf{Linear response theory.}  We treat the external electric field as a perturbation and assess the response of the system order-by-order in powers of $\epsilon = |\evec|$.  We work at linear order in $\epsilon$, which means that we neglect any terms that are $O(\epsilon^2)$. We take the unperturbed fluid to be at rest in the homogeneous inertial coordinates. The perturbed Landau velocity is defined by $q^\mu(x)=0$ in the presence of the field. It is useful to note  
\ba{
    & E^0 = O(\epsilon^2)
	\ , \quad 
	E^i = O(\epsilon^1)
	\ , \quad 
	\avec = O(\epsilon^1) 
	\ , \quad 
	\uvec = O(\epsilon^1) 
	\ , \quad 
	\\ & \quad 
	B^0 = 0 
	\ , \quad 
	B^i = O(\epsilon^2)
	\ , \quad 
	\hat{f}^s = O(\epsilon^0)
	\ , \quad 
	\df^s = O(\epsilon^1)
	\per \nonumber
} 
\end{itemize}

\paragraph{Accelerated charged plasma.}
If the plasma is charged ($\mu_V \neq 0$ implies $n_\mathrm{em} \neq 0$), then the electric field $\Evec = \evec$ induces a nonzero acceleration $\avec = \tfrac{\dd}{\dd t} \uvec \propto \evec$, which we calculate in the next section. 
Consequently, the power counting requires $\uvec = O(\epsilon^1)$.  
Recall from \eref{eq:f_param} that the equilibrium Fermi-Dirac or Bose-Einstein distribution function, $\bar{f}^s$, depends on the fluid 4-velocity $u^\mu = (\gamma, \gamma \uvec)$.  
The consistent perturbative expansion is 
\begin{subequations}
\bes{\label{eq:fb_to_ft}
	& \bar{f}^s(\pvec,t) =
    \hat{f}^s(|\pvec|) + \tfrac{1}{T} \, w^s(|\pvec|) \, \pvec \cdot \uvec(t) + O(\epsilon^2)
}
where the first term is $O(\epsilon^0)$, the second term is $O(\uvec) = O(\epsilon^1)$, and we've defined 
\ba{
	\hat{f}^s(p) & = \frac{1}{\ee^{(E_p - \mu^s) / T} - \qs^s}\com \quad\text{where}\quad E_p=|\pvec|\com \label{eq:ft_def} \\ 
	w^s(p) & = - T \tfrac{\dd}{\dd p} \hat{f}^s(p) = \hat{f}^s(p) \bigl( 1 + \qs^s \hat{f}^s(p) \bigr) \label{eq:w_def} 
	\per
}
\end{subequations}
In the next section, we will discuss how the second term has a strong effect on the conductivity, which has been overlooked in earlier work. 

\section{Conductivities}
\label{sec:conductivities}

In this section, we specify constitutive relations for the currents and thereby introduce the conductivities, $\sigma_V = \sigma_\mathrm{em}/(-e)$ and $\sigma_A$.  
We identify how the charged plasma leads to an acceleration term in the Boltzmann equation corresponding to a non-dissipative drift of charged particles. 
We clarify and emphasize how this acceleration term, along with the Landau frame condition, must be handled with care in order to derive a correct expression for $\sigma_V$ at nonzero $\mu_V$. 

\paragraph{Constitutive relations in Landau frame.}
We write the Landau-frame linear constitutive relations as\footnote{
A conductivity defined by the constitutive relation $j_a^\mu = \sigma_a E^\mu$ is not invariant under hydrodynamic-frame shifts, since $j_a^\mu$ is not invariant \pref{eq:shifts}.  One can define a frame-independent conductivity through the constitutive relation $\mathcal{J}_a^\mu = \sigma_a E^\mu$ as in \eref{eq:intr}.  The frame-dependent conductivity coincides with the frame-independent conductivity when the former is evaluated in the Landau frame, and this is what we calculate.  The bulk and shear terms are absent: $\zeta = 0$ for a conformal fluid, and homogeneity makes the projected velocity gradient entering the shear tensor sub-leading, $\nabla^\mu u^\nu = O(\epsilon^2)$.
} 
\bsa{eq:J_constitutive}{
	J_V^\mu & = n_V \, u^\mu + \sigma_V E^\mu + O(\epsilon^2) \label{eq:JV_constitutive} \\ 
	J_A^\mu & = n_A \, u^\mu + \sigma_A E^\mu + O(\epsilon^2) \label{eq:JA_constitutive} \\ 
	T^{\mu\nu} & = \mathcal{E} \, u^\mu u^\nu - \mathcal{P} \, \Delta^{\mu\nu} + O(\epsilon^2) \label{eq:T_constitutive} 
	\com
}
where the homogeneous dynamical variables are only functions of the time coordinate $t$.  
The electric charge $q_\mathrm{em}^s$ and the vector charge $q_V^s$ are related by $q_\mathrm{em}^s = - e q_V^s$; it follows that $J_\mathrm{em}^\mu = - e J_V^\mu$ is the electric charge current, and $\sigma_\mathrm{em} = - e \sigma_V$ is the electrical conductivity.  
The relation $j_V^\mu = \sigma_V E^\mu$ is Ohm's law, and the relation $j_A^\mu = \sigma_A E^\mu$ 
is known as the chiral electric separation effect (CESE) \cite{Huang:2013iia}. 

\paragraph{Conductivities.}
The vector charge conductivity $\sigma_V$ and the axial vector charge conductivity $\sigma_A$ are given by the Landau frame relations
\bsa{eq:sigma_def}{
	\sigma_V & = \frac{E \cdot J_V}{E \cdot E} + O(\epsilon^2) \label{eq:sigmaV_def} \\ 
	\sigma_A & = \frac{E \cdot J_A}{E \cdot E} + O(\epsilon^2) \label{eq:sigmaA_def}
	\com
}
where we have used $E \cdot j_a = E \cdot J_a$ because $E \cdot u = u_\mu F^{\mu\nu} u_\nu = 0$.  
Kinetic theory allows $J_V^\mu$ and $J_A^\mu$ to be calculated in terms of $f^s(\pvec, \xvec, t)$ through \eref{eq:JV_JA_T_from_f}.  
After also adopting the parametrization in \eref{eq:f_param}, we reach the relations 
\bsa{eq:sigma_from_df}{
	\sigma_V & = \sum_s g^s q_V^s \! \int \! \! \frac{\dd^3\pvec}{(2\pi)^3} \, \frac{E \cdot p}{E\cdot E} \frac{1}{E_\pvec} \, \df^s(\pvec,t) + O(\epsilon^2) \label{eq:sigmaV_from_df} \\ 
	\sigma_A & = \sum_s g^s q_A^s \! \int \! \! \frac{\dd^3\pvec}{(2\pi)^3} \, \frac{E \cdot p}{E\cdot E} \frac{1}{E_\pvec} \, \df^s(\pvec,t) + O(\epsilon^2) \label{eq:sigmaA_from_df} 
	\per
}
These integrals receive no contribution from $\bar{f}^s$, since $\bar{J}_a^\mu = \bar{n}_a u^\mu$ and $E \cdot u = 0$. In the homogeneous inertial coordinates, $\bar f^s$ carries the convective charge currents and the full energy flux to linear order, while $\df^s$ carries the dissipative charge currents. 

\paragraph{Acceleration.}
We derive an expression for the acceleration $\avec = \dd\uvec/\dd t$ of the Landau-frame velocity by differentiating the energy-momentum tensor and using the continuity equation: 
\ba{\label{eq:acceleration_derivation}
	T^{\mu\nu} 
	& = \mathcal{H}
    \, u^\mu u^\nu - \mathcal{P} \, \eta^{\mu\nu} + O(\epsilon^2) \qquad \text{(from \eref{eq:T_constitutive})} \\ 
	0 & = \partial_\mu T^{\mu\nu} - \tensor{F}{^\nu_\sigma} J_\mathrm{em}^\sigma \qquad \text{(from \eref{eq:continuity_eqns})} \nn 
	0 & = \mathcal{H}
    \, \bigl[ (\partial \cdot u) u^\nu + (u \cdot \partial) u^\nu \bigr] + u^\nu (u \cdot \partial)
    \mathcal{H}
    - \partial^\nu \mathcal{P} - \tensor{F}{^\nu_\sigma} J_\mathrm{em}^\sigma + O(\epsilon^2) 
    \per \nonumber
}
Recall that $\mathcal{H} = \mathcal{E} + \mathcal{P}$ is the plasma's enthalpy. 
The spatial components give the leading-order relation $0 = \mathcal{H} \, \avec - \evec\, n_\mathrm{em} + O(\epsilon^2)$, that
leads to the acceleration 
\bes{ \label{eq:landau_acceleration}
	\avec 
	& = \frac{n_\mathrm{em}}{\mathcal{E} + \mathcal{P}} \, \evec + O(\epsilon^2) 
	\per 
}
It is important to emphasize that this acceleration is nonzero for a charged plasma; \ie{}, $n_\mathrm{em} \neq 0$ when $\mu_V \neq 0$. 

\paragraph{Linearized Boltzmann equation.}
With no magnetic field, a homogeneous plasma, and a homogeneous, static $\Evec = \evec$, the external force is $\Fvec_\mathrm{ext}^s = q_\mathrm{em}^s \evec$, the gradient term drops, and the Boltzmann equation \pref{eq:Boltz_eqn_general} reduces to 
\ba{\label{eq:Boltz_eqn}
	\tfrac{\partial}{\partial t} f^s(\pvec,t) + q_\mathrm{em}^s \, \evec \cdot \tfrac{\partial}{\partial \pvec} f^s(\pvec,t) = -(Cf)^s(\pvec,t)
	\per
}
Expanding order-by-order in powers of $\epsilon$ leads to two equations, corresponding to the $O(\epsilon^0)$ and $O(\epsilon^1)$ terms. 
At $O(\epsilon^0)$, the equation is satisfied trivially, since $\hat{f}^s$ is independent of $t$ and $(Cf)^s(\pvec,t)$ vanishes for $f^s = \hat{f}^s$.  
For the stationary first-order distortion $\df^s(\boldsymbol p)$ in the uniformly accelerating plasma, the linearized equation is 
\ba{\label{eq:Boltz_eqn_df}
	\Bigl[ \frac{\avec \cdot \pvec}{T} - q_\mathrm{em}^s \, \frac{\evec \cdot \phat}{T} \Bigr] w^s(|\pvec|) = -(C\df)^s(\pvec) 
	\com
}
where $\avec = \dd \uvec / \dd t$ is the acceleration of the Landau-frame velocity. 
The first term arises from the time derivative of the boosted equilibrium distribution, and the second term arises from its momentum gradient. 
We have used the identity $\partial_{\pvec}\hat f^s(|\pvec|) = -(\hat\pvec/T)\,w^s(|\pvec|)$, and the symbol $(C\df)^s$ denotes the $O(\epsilon)$ contribution to $(Cf)^s$. 
The time dependence of $\df$ is ignored as we wish to characterize the static response of the fluid and we only kept terms up to $O(\epsilon^2)$. 

\paragraph{Consistency.}
Before we continue, it is instructive to draw attention to an important detail regarding the Boltzmann equation \pref{eq:Boltz_eqn_df}.  
The left-hand side contains not only the term proportional to the charge via the Lorentz-force term, but also a term accounting for the acceleration of the charged plasma.
This acceleration term is vanishing when $n_\mathrm{em} = 0$, which is the case considered in \rref{Arnold:2000dr}.
However, when $n_\mathrm{em} \neq 0$, which occurs when the chemical potential $\mu_V \neq 0$, this term is necessary to keep the consistency of the Boltzmann equations. 
For instance, this term requires $\df^s$ to be nonzero for the photons $s = \gamma$, since the plasma as a whole accelerates, and the photons are dragged along by collisions with the fermions, even though $q_\mathrm{em}^\gamma = 0$. 
Substituting \eref{eq:landau_acceleration} into \eref{eq:Boltz_eqn_df} combines the force and acceleration terms into a source with effective charge weight $q_\mathrm{em}^s - (n_\mathrm{em}/\mathcal H) p$.
This subtraction removes the net momentum moment from the kinetic source, just as the subtraction in \eref{eq:inv} removes the momentum overlap from the measured current.

\paragraph{Linear response ansatz.}
Since the linearized Boltzmann equation \pref{eq:Boltz_eqn_df} is linear in $\df^s$ and its left-hand side is proportional to $\evec \cdot \phat$, these observations motivate the ansatz \citep{Arnold:2000dr}
\ba{\label{eq:df_to_chi}
	\df^s(\pvec) = - w^s(|\pvec|) \, \frac{\evec \cdot \phat}{T^2} \, \chi^s(|\pvec|)
	\per
}
Putting this ansatz into \eref{eq:Boltz_eqn_df} causes the factor of $\evec \cdot \phat/T^2$ to divide out of both sides.  
What remains is the reduced linearized Boltzmann equation, 
\ba{\label{eq:Boltz_eqn_chi}
\boxed{
	S^s(p) = (C\chi)^s(p) 
	\qquad \text{where} \qquad 
	S^s(p) = e T \Bigl( q_V^s - \acc \, \frac{p}{T} \Bigr) w^s(p) 
}
\com
}
which is an integral equation for a set of \chinames $\chi^s$ of a single momentum variable.  
In this expression, $S^s(p)$ is the source, $(C\chi)^s(p) = - \frac{T^2}{\evec \cdot \phat} (C\df)^s(\pvec)$ is the reduced collision operator \pref{eq:Cchi}, and the charge-to-enthalpy ratio 
\ba{\label{eq:accel_def}
	\acc 
	= \frac{n_V T}{\mathcal{E} + \mathcal{P}} 
	= \frac{\sum_s \, g^s q_V^s \int \! \! \frac{\dd^3 \pvec}{(2\pi)^3} \, T \hat{f}^s(|\pvec|)}{\sum_s \, g^s \int \! \! \frac{\dd^3 \pvec}{(2\pi)^3} \, \frac{4}{3} |\pvec| \hat{f}^s(|\pvec|)} + O(\epsilon^2) 
	\com
}
is proportional to the acceleration felt by the charged plasma.   

\paragraph{Conductivity.}
Using the linear response ansatz, the conductivities \pref{eq:sigma_from_df} are expressed as 
\begin{subequations}\label{eq:sigma_from_chi}
\begin{empheq}[box=\fbox]{align}
    \label{eq:sigmaV_from_chi}
	\sigma_V & = - \frac{1}{3T^2} \sum_s g^s q_V^s \! \int_0^\infty \! \dd p \, \frac{p^2}{2\pi^2} \, w^s(p) \, \chi^s(p) + O(\epsilon^2) \\ 
    \label{eq:sigmaA_from_chi}
	\sigma_A & = - \frac{1}{3T^2} \sum_s g^s q_A^s \! \int_0^\infty \! \dd p \, \frac{p^2}{2\pi^2} \, w^s(p) \, \chi^s(p) + O(\epsilon^2)  
	\per
\end{empheq}
\end{subequations}
The angular integrals were evaluated using the identity $\int \! \dd\Omega_{\phat} \, \hat p_i \hat p_j = \tfrac{4\pi}{3} \delta_{ij}$.  

\paragraph{Landau constraint.}
By using the linear response ansatz \pref{eq:df_to_chi} to express $\df^s$ in terms of $\chi^s$,  several of the constraints in \eqref{eq:df_constraints} are satisfied trivially.  
The three constraints enforcing that $\df^s$ carries no charge or energy density are satisfied since $\df^s \propto (\Evec \cdot \phat) \, \chi^s(|\pvec|)$ and the angular integrals vanish at $O(\epsilon^1)$ for any $\chi^s(p)$.  
The Landau constraint does not vanish trivially, but instead imposes a restriction on the functions $\chi^s(p)$ given by\footnote{We posed the Landau frame condition as an implicit definition of $u^\mu$.  Although the explicit dependence on $\uvec$ has dropped out of the Landau frame condition expressed here, it enters implicitly through $\df^s \sim \chi^s$. We are now interpreting the Landau frame condition as a constraint on the \chinames $\chi^s(p)$.  } 
\begin{equation}\label{eq:dJV_dJA_dT_constraints_chi}
\boxed{
	\sum_s g^s \! \int_0^\infty \! \dd p \, \frac{p^2}{2\pi^2} \, p w^s(p) \, \chi^s(p) = O(\epsilon^2) 
}
	\per
\end{equation}

\paragraph{Strategy and zero mode.}
At this point, the plan for calculating the conductivities is becoming clear.  
First, we must solve the linearized Boltzmann equation \pref{eq:Boltz_eqn_chi} to find the five \chinames $\chi^s(p)$ (one for each particle species).  
Second, we must ensure that these \chinames respect the Landau frame condition \pref{eq:dJV_dJA_dT_constraints_chi}.  
Third and finally, we must calculate conductivities, $\sigma_V$ and $\sigma_A$, by evaluating the integrals in \eref{eq:sigma_from_chi}.  
However, one difficulty presents itself.  
If $\chi^s(p)$ must solve the Boltzmann equation \textit{and} satisfy the Landau constraint, then it appears that the system is over-constrained.  
Our salvation comes from the observation that the Boltzmann equation does \textit{not} completely determine the $\chi^s(p)$. 

First, observe from \eref{eq:Cchi} that if the \chinames $\chi^s(p)$ are equal to one another and proportional to $p$, then the collision integral vanishes:
\footnote{The collision operator is derived from a theory with exact Poincaré invariance, and it preserves this symmetry. Specifically for a boost $\bvec=-T^{-1}\kappa\evec=O(\epsilon)$ the one-particle phase space distribution function $f(x,p)\mapsto f(x,p)-T^{-2}\kappa p\,\evec\cdot \hat\pvec \, w^s(p)+O(\epsilon^2)$, which corresponds to $\chi_{\rm boost}^s(p) = \kappa p$. Momentum conservation then implies that $(C\chi_{\rm boost})^s(p)=0$. Put differently, a symmetry transformation maps an equilibrium distribution to another equilibrium distribution, for which the collision term should also vanish.}
\ba{\label{eq:zero_mode}
	\chi_{\rm boost}^s(p) = \kappa \, p 
	\qquad \Rightarrow \qquad 
	(C\chi_{\rm boost})^s(p) = 0 
	\per
}
In other words, $\chi_{\rm boost}^s(p) = \kappa \, p$ is a zero mode of the collision operator.  
The zero-mode condition \pref{eq:zero_mode} may be rewritten to resemble the form of the Landau constraint \pref{eq:dJV_dJA_dT_constraints_chi}, and we find for \emph{arbitrary} \chinames $\chi^s(p)$:
\begin{equation}
    \label{eq:momentum_conserve_C_chi}
    \sum_s g^s\int_0^\infty \! \rd p \, \frac{p^2}{2\pi^2} \, p \, (C\chi)^s(p) = 0 
    \com
\end{equation}
which follows as a consequence of momentum conservation. 
In the specific case of $(C\chi)^s(p)\propto w^s(p)\chi^s(p)$, \erefs{eq:dJV_dJA_dT_constraints_chi}{eq:momentum_conserve_C_chi} are equivalent conditions; however, for a general collision operator, they are not. 

As boosts constitute a zero mode of the collision operator, it is not possible to determine $\kappa$ from the linearized Boltzmann equation \pref{eq:Boltz_eqn_chi}.  
Thankfully, the Landau frame condition is not oblivious to the zero mode, and it fixes the value of $\kappa$. 
For a neutral plasma with $\mu_V = 0$, the Landau frame condition imposes $\kappa = 0$, but for a charged plasma $\kappa = O(\mu_V)$ is nonzero.\footnote{  
To see this, consider the operation that exchanges particles with their C conjugate states as $e_R \leftrightarrow \bar{e}_L$ and $e_L \leftrightarrow \bar{e}_R$.  
It sends $q_V^s \to -q_V^s$ while leaving $q_A^s$ unchanged, so at $\mu_V = 0$ it leaves $\mu^s$, $\hat{f}^s$, and $w^s$ invariant.  The source \pref{eq:Boltz_eqn_chi} is then odd under this operation and so is $\chi^s$, whereas the zero mode $\kappa p$ is even, and the Landau condition removes the even part.  For a charged plasma the argument fails: $\kappa$ is nonzero and grows with increasing $\mu_V$.  }
Correctly calculating $\kappa$ is important, since the zero mode \textit{does} contribute to the conductivities.  
In \aref{app:numerical}, we present the numerical method that we use to solve the constrained system, which generalizes the approach laid out in \rref{Arnold:2000dr}.  

\section{Relaxation time approximation}
\label{sec:relax}

\paragraph{Overview.} 
In \sref{sec:conductivities}, we outlined how to calculate conductivities in the Landau frame, and in \sref{sec:numerical} we present results that were derived by numerically evaluating the collision integral and solving the linearized Boltzmann equation.   
In order to build intuition for those numerical results, in this section we derive analytical expressions for the conductivities by using the relaxation time approximation to simplify the collision integral.  

\paragraph{Literature.}
Several groups have used the relaxation time approximation to calculate the vector and axial conductivities for a relativistic electron-positron plasma \cite{Rybalka:2018uzh,Formanek:2021blc} (see also \cite{Heiselberg:1993cr,Rocha:2025rkl}). 
We summarize some results here and convert $\sigma_V = \sigma_\mathrm{em} / (-e)$ as needed:
\ba{
    \label{eq:RGS_sigV}
    & \text{Rybalka, Gorbar, and Shovkovy \citep{Rybalka:2018uzh}} \nonumber\\ 
    & \quad \Rightarrow \quad 
    \sigma_V = - e \tau T^2 \bigg[ \frac{1}{9} + \frac{1}{3 \pi^2} \frac{\mu_A^2}{T^2} + \frac{1}{3 \pi^2} \frac{\mu_V^2}{T^2} \bigg] 
    \com \\
    \label{eq:RGS_sigA}
    & \quad \Rightarrow \quad 
    \sigma_A =  - e \tau T^2 \biggl[ \frac{2}{3 \pi^2} \frac{\mu_V \mu_A}{T^2} \biggr]
    \com 
}
where $\tau$ is the relaxation time, assumed to be independent of momentum; see below.

\paragraph{The BGK operator.}
In general, the linearized collision integral $(C\df)^s(\pvec)$ for species-$s$ particles entails an integral over the distribution functions for all species-$r$ particles.  
Since the collision integral vanishes for a system that is in equilibrium, \ie{} $\df^s(\pvec) = 0$, it is natural to approximate the collision operator using the Bhatnagar–Gross–Krook (BGK) operator \cite{Bhatnagar:1954zz} by writing 
\begin{align}\label{eq:relax_gen_def}
    (C\df)^s(\pvec) & \approx \frac{\df^s(\pvec)}{\tau} 
    \qquad \Rightarrow \qquad 
    (C\chi)^s(p) \approx w^s(p)\frac{\chi^s(p)}{\tau} 
    \per
\end{align}
This replacement is known as the relaxation time approximation \cite{Anderson:1974nyl} (see also \cite{Hakim_book}). 
The parameter $\tau$ is called the relaxation time, and it represents the characteristic time for a disturbed system to return to equilibrium.  

\paragraph{Relaxation time solution.}
Using the relaxation time approximation \pref{eq:relax_gen_def}, the linearized Boltzmann equation \pref{eq:Boltz_eqn_chi} is solved by  
\begin{align}\label{eq:RTA_sol_chi_s}
    \chi^s(p)= \tau \, e \, T \, \Bigl[ q_V^s - R_V \frac{p}{T} \Bigr] 
    \com
\end{align}
where $R_V$ was given in \eref{eq:accel_def}.
On the subspace of solutions \pref{eq:RTA_sol_chi_s}, the BGK operator \pref{eq:relax_gen_def} conserves momentum, meaning that \eref{eq:momentum_conserve_C_chi} is satisfied.
When charge conjugation symmetry is imposed on the system, the perturbations $\chi^s(p)$ will have the same magnitude but opposite signs between particles and antiparticles.
Consequently, the Landau condition will always be satisfied for any $\tau$, if the photons are in equilibrium.

\paragraph{Conductivities.}
The conductivities, $\sigma_V$ and $\sigma_A$, are computed by performing the integrals in \eref{eq:sigma_from_chi} using \eref{eq:RTA_sol_chi_s}.
Since $w^s(p)= -T \dd \hat{f}^s / \dd p =(q_V^s)^{-1} T \dd \hat{f}^s / \dd \mu_V$ for $\mu^s \neq 0$, integration by parts allows the conductivities to be expressed as 
\bsa{eq:sigmaV_sigmaA_RTA}{
	\sigma_V & = - e \tau T^2 \Bigg(\frac{1}{3T^2}\frac{\partial n_V}{\partial \mu_V}-\frac{R_V n_V}{T^3}\Bigg) + O(\epsilon^2) \com \\
	\sigma_A & = - e \tau T^2 \Bigg(\frac{1}{3T^2}\frac{\partial n_A}{\partial \mu_V}-\frac{R_V n_A}{T^3}\Bigg) + O(\epsilon^2) 
	\com
}
where $n_V$ and $n_A$ are given by \eref{eq:nV_nA_Ecal_bar}.  
Writing out these expressions, the conductivities are 
\begin{empheq}[]{align}
    \label{eq:sigmaV_RTA}
	\sigma_V 
    & = -e \tau T^2 \Bigg[ 
    \frac{1}{9} 
    + \frac{1}{3\pi^2} \frac{\mu_A^2}{T^2} 
    + \frac{1}{3\pi^2} \frac{\mu_V^2}{T^2} 
    - \frac{\frac{1}{6}\frac{\mu_V^2}{T^2}\big( T^2 + \tfrac{3}{\pi^2}\mu_A^2 +\tfrac{1}{\pi^2} \mu_V^2\big)^2}{ \tfrac{11\pi^2}{30}  T^4 + (\mu_V^2 + \mu_A^2) T^2 + \tfrac{(\mu_V^4 + 6 \mu_V^2 \mu_A^2 + \mu_A^4)}{2\pi^2} }
    \Bigg] \\ 
    \label{eq:sigmaA_RTA} 
	\sigma_A 
    & = -e \tau T^2 \Bigg[ 
    \frac{2}{3\pi^2} \frac{\mu_V\mu_A}{T^2} 
    - \frac{\tfrac{1}{6}\tfrac{\mu_V \mu_A}{T^2}\big(T^2 + \tfrac{3}{\pi^2}\mu_A^2 +\tfrac{1}{\pi^2} \mu_V^2\big)\big(\tfrac{1}{\pi^2} \mu_A^2 + \tfrac{3}{\pi^2} \mu_V^2 + T^2\big)}{ \tfrac{11\pi^2}{30}  T^4 + (\mu_V^2 + \mu_A^2) T^2 + \tfrac{ (\mu_V^4 + 6 \mu_V^2 \mu_A^2 + \mu_A^4)}{2\pi^2} } 
    \Bigg] \per
\end{empheq}
The last term in \eref{eq:sigmaV_RTA} is $-R_V n_V/T^3$, and the last term in \eref{eq:sigmaA_RTA} is $-R_V n_A/T^3$, where $R_V$ \pref{eq:accel_def} arises from the acceleration term in the linearized Boltzmann equation. 

\paragraph{Small chemical potentials.}
If the chemical potentials are small in comparison with the temperature, we identify the leading terms in square brackets as 
\begin{empheq}[]{align}
    \label{eq:sigmaV_RTA_small_mu}
	\sigma_V 
    & \approx -e \tau T^2 \Bigg[ 
    \frac{1}{9} 
    + \frac{1}{3\pi^2} \frac{\mu_A^2}{T^2} 
    \RiceBlue{\, - \, \frac{4}{33\pi^2} \frac{\mu_V^2}{T^2}} 
    + O(\mu^4/T^4)
    \Bigg] \\ 
    \label{eq:sigmaA_RTA_small_mu} 
	\sigma_A 
    & \approx -e \tau T^2 \Bigg[ 
    \RiceBlue{\frac{7}{33\pi^2} \frac{\mu_V\mu_A}{T^2}} 
    + O(\mu^4/T^4)
    \Bigg] \per 
\end{empheq}
We do not calculate $\tau$ from first principles, but we expect that it has an $O(\mu^2/T^2)$ sub-leading dependence on chemical potential, which is not shown here.\footnote{
The RTA result \pref{eq:sigmaV_RTA_small_mu} would equal the LLA result \pref{eq:sigmaV_LLA_fixed} if $\tau = \frac{141.27}{e^4 \, T \ln e^{-1}} [ 1 + 0.1900 \, \mu_A^2 / T^2 - 0.0194 \, \mu_V^2 / T^2 + O(\mu^4/T^4) ]$.  The authors of \rref{Boyanovsky:2002te} derived a Fokker-Planck equation in the leading-log approximation at $\mu = 0$, and identified a transport time scale.  If we identify the relaxation time with their transport time, then $\tau = \frac{24 \pi}{e^4 \, T \ln e^{-1}}[1- 3 \mu_A^2/\pi^2 T^2 -3\mu_V^2/\pi^2 T^2+O(\mu^4/T^4)]$, after generalizing to nonzero chemical potential.}
Our expressions for $\sigma_V$ and $\sigma_A$ in \erefs{eq:sigmaV_RTA_small_mu}{eq:sigmaA_RTA_small_mu} can be compared with the results from \rref{Rybalka:2018uzh} that appear in \erefs{eq:RGS_sigV}{eq:RGS_sigA}.  
Our calculation differs by the acceleration-dependent terms, which were overlooked by the authors of \rref{Rybalka:2018uzh}.  
These acceleration-dependent terms have a significant impact on the conductivities, indicated by the \RiceBlue{blue terms}. 
When our expressions are expanded for small chemical potentials, the acceleration-dependent term in $\sigma_V$ flips the sign of the coefficient of $\mu_V^2/T^2$.  
This implies that $\sigma_V$ is a decreasing function at small $\mu_V$, provided that $\tau$ has a weak dependence on $\mu_V$.  

\paragraph{Large chemical potentials.}
If the chemical potentials are large in comparison with the temperature, we identify the leading terms in square brackets as 
\ba{
    \label{eq:sigmaV_RTA_large_mu}
    \sigma_V & \approx  - e \tau T^2 \times \begin{cases}
    \frac{1}{9} + \frac{1}{3\pi^2} \frac{\mu_A^2}{T^2} +O(\mu_V^{-2})
    & , \quad \text{$\mu_V \to \infty$, fixed $\mu_A$} \\ 
    \frac{1}{3\pi^2} \frac{\mu_A^2}{T^2} + O(\mu_A^0)& , \quad \text{$\mu_A \to \infty$, fixed $\mu_V$} \\ 
    \frac{1}{9} + O(\mu^{-2}) & , \quad \text{$\mu \to \infty$, fixed $\theta = \pm \pi/4$} \\ 
    \frac{1}{6\pi^2} \frac{(\cos\theta+\cos3\theta)^2}{3-\cos4\theta} \frac{\mu^2}{T^2} +O(\mu^{0}) & , \quad \text{$\mu \to \infty$, fixed $\theta \neq \pm \pi/4$ mod $\pi$}
    \end{cases} \\ 
    \label{eq:sigmaA_RTA_large_mu}
    \sigma_A & \approx - e \tau T^2 \times \begin{cases}
    -\frac{1}{3\pi^2}\frac{\mu_V\mu_A}{T^2} +O(\mu_V^{-1}) & , \quad \text{$\mu_V \to \infty$, fixed $\mu_A$} \\ 
    -\frac{1}{3\pi^2}\frac{\mu_V\mu_A}{T^2}+O(\mu_A^{-1}) & , \quad \text{$\mu_A \to \infty$, fixed $\mu_V$} \\ 
    \pm \frac{7\pi^2}{180 } \frac{T^2}{\mu^2} + O(\mu^{-4})& , \quad \text{$\mu \to \infty$, fixed $\theta = \pm \pi/4$} \\ 
    -\frac{1}{3\pi^2} \frac{(\cos2\theta)^2 \sin2\theta}{3-\cos4\theta} \frac{\mu^2}{T^2} + O(\mu^{0})& , \quad \text{$\mu \to \infty$, fixed $\theta \neq \pm \pi/4$ mod $\pi$}
    \end{cases}
}
where $\mu_A = \mu \cos\theta$ and $\mu_V = \mu \sin\theta$.  
In the degenerate regime, the relaxation time is expected to scale strongly with the chemical potentials.  
The authors of \rref{Heiselberg:1991px,Heiselberg:1993cr} estimate the relaxation time by calculating the momentum stopping time.  
This represents the time scale on which two counter-propagating fluids are brought to rest by collisions, which provide an effective friction.  
For our charged and chiral electron/positron plasma, we find the momentum stopping time to be 
\bes{\label{eq:momentum_stop_time}
    \frac{1}{\tau} & = 
    \frac{4}{\pi} \alpha^2 \, 
    \frac{a_R \, a_L \, ( b_R + b_L )}{2\, b_R \, b_L}
    \times 
    \begin{cases}
    \frac{3}{2} \frac{\pi^3}{12}\frac{T^2}{m_D} 
    & , \quad \text{SPS method} \\ 
    \frac{\Gamma(\tfrac{8}{3}) \zeta(\tfrac{5}{3}) (2\pi)^{2/3}}{6} \frac{T^{5/3}}{m_D^{2/3}} + \frac{\pi^3}{12}\frac{T^2}{m_D} 
    & , \quad \text{HTL method} 
    \end{cases}
    \com
}
for $T \ll m_D \ll |\mu_R|, |\mu_L|$.  
Here we've introduced the chiral chemical potentials, $\mu_R = \mu_V + \mu_A$ and $\mu_L = \mu_V - \mu_A$, and we've defined $a_a = \mu_a^2 + \pi^2 T^2/3$ and $b_a = \mu_a^4 + 2\pi^2 \mu_a^2 T^2 + 7\pi^4 T^4/15$.  
For example, if $\mu_V = 0$ and $\mu_R = - \mu_L = \mu_A$ then the two counter-propagating fluids consist of $e_R$ and $\bar{e}_L$.  
The momentum-stopping time depends on the method that we adopt to model medium effects, which is described in \aref{sec:thermal}.  
The first line shows our result for the oversimplified static pole shift (SPS) method, and the second line shows our result for the more reliable hard thermal loop (HTL) method.  
The Debye mass $m_D$ is given by \eref{eq:mDsq}, which has $m_D \approx e \mu / \pi$ for $T \ll \mu$.  
Using the SPS method, the relaxation time is parametrically $\tau \sim \mu$, whereas it is $\tau \sim \mu^{2/3}$ when using the HTL method.  
Stronger Debye screening cuts off small-angle scattering and so lengthens the stopping time. 
We observe the same behavior for large chemical potential in our numerical results that are presented in \sref{sec:numerical}, and this analytical calculation provides an intuitive understanding. 

For $\mu_A = 0$ we have $\mu_R = \mu_L = \mu_V$, and the degenerate plasma with $|\mu_V| \gg T$ consists of only electrons or only positrons, depending on the sign of $\mu_V$.  
For this system, there are no counter-propagating fluids, since the two components have the same charge and drift together.
The time scale to relax the current is not the momentum stopping time, but rather it is the relaxation time for thermal conduction, which has been computed for a QCD plasma \cite{Heiselberg:1991px,Heiselberg:1993cr,Heiselberg:1994ms}.  
In our electron/positron plasma with $\mu_A = 0$ we find it to be 
\ba{\label{eq:heat_current_time}
    \frac{1}{\tau} =
    \frac{4}{\pi} \alpha^2 \frac{\mu_V^2}{m_D^2} \times
    \begin{cases}
    \frac{\pi^3}{2} \frac{T^2}{m_D}
    & , \quad \text{SPS method} \\[2.2ex]
    \frac{6 \zeta(3)}{\pi^2} \, T
    + \frac{4^{1/3} \Gamma(\frac{14}{3}) \zeta(\frac{11}{3})}{\pi^{4/3}} \frac{T^{5/3}}{m_D^{2/3}}
    - \frac{\pi^3}{5} \frac{T^2}{m_D}
    & , \quad \text{HTL method}
    \end{cases}
    \com
}
for $T \ll (m_D \approx e \mu_V / \pi) \ll |\mu_V|$.  
The different parametric dependence on $\mu_V$ and $T$ arises because the charge conductivity entails a momentum transfer, whereas the thermal conductivity entails an energy transfer and for $T \ll m_D$ these are $q \sim (m_D^2 T)^{1/3}$ and $\omega \sim T$ \cite{Heiselberg:1991px}. 
Note that as $|\mu_V| \to \infty$ the formula gives $1/\tau \to 6 \zeta(3) \alpha T / \pi^3$, independent of $\mu_V$.

\section{Leading-log approximation}
\label{sec:leading_log}

\paragraph{Overview.}  
In \sref{sec:numerical}, we present our numerical results, which were derived by solving the linearized Boltzmann equation \pref{eq:Boltz_eqn_chi} and the Landau constraint \pref{eq:dJV_dJA_dT_constraints_chi} together using numerical methods.  
In those calculations, we use the full collision integral, provided in \aref{app:collision_operator}.  
However, it is illuminating to derive semi-analytical expressions for the conductivities by adopting the leading-log approximation.  
This approach keeps only the small-angle (Coulomb-log enhanced) part of the collision integral, which dominates as $e \to 0$. 
The electrical conductivity in massless QED at finite chemical potentials was calculated by the authors of \rref{Huang:2013iia}, and we reproduce their result in \eref{eq:HL_sigV}; however, we find a disagreement with their result at non-zero $\mu_V$. 
We highlight these differences and their consequences in the remainder of this section.
We closely follow the calculation of \rref{Arnold:2000dr} and make the appropriate generalizations. 

\paragraph{Results from the literature.}  
The leading-log approximation has been used by several groups to calculate electrical conductivities for a relativistic electron-positron plasma.  
We summarize their results here and convert $\sigma_V = \sigma_\mathrm{em} / (-e)$ as needed: 
\ba{
    \label{eq:AMY1_sigV}
    & \text{Arnold, Moore, and Yaffe (AMY1) \citep{Arnold:2000dr}} \\ 
    & \quad \Rightarrow \quad 
    \sigma_V = - \frac{T}{e^3 \ln e^{-1}}
    \biggl[ 
    15.6964
    + O\left(\frac{\mu^2}{T^2}\right) 
    \biggr]
    \nn 
    \label{eq:AMY2_sigV}
    & \text{Arnold, Moore, and Yaffe (AMY2) \citep{Arnold:2003zc}} \\ 
    & \quad \Rightarrow \quad 
    \sigma_V = - \frac{T}{e^3 \ln m_\ast / m_D}
    \biggl[ 
	15.696
    + O\left(\frac{\mu^2}{T^2}\right) 
    \biggr]
    \quad \text{where} \quad 
	m_\ast / T = 2.470 
    \nn
    \label{eq:HL_sigV}
    & \text{Huang and Liao (HL) \citep{Huang:2013iia}} \\ 
    & \quad \Rightarrow \quad 
    \sigma_V = - \frac{T}{e^3 \ln e^{-1}} \biggl[
    15.6952 
    + 7.76052 \; \frac{\mu_A^2}{T^2} 
    + 7.76052 \; \frac{\mu_V^2}{T^2} 
    + O\left(\frac{\mu^4}{T^4}\right) 
    \biggr] 
    \nn 
    \label{eq:HL_sigA}
    & \text{Huang and Liao (HL) \citep{Huang:2013iia}} \\ 
    & \quad \Rightarrow \quad 
    \sigma_A = 
    -\frac{T}{e^3 \ln e^{-1}}
    \biggl[ 
    20.499 \; \frac{\mu_V \mu_A}{T^2} 
    + O\left(\frac{\mu^4}{T^4}\right) 
    \biggr] 
	\per \nonumber
}
AMY2 \cite{Arnold:2003zc} provides a next-to-leading-log approximation with $m_D = e T / \sqrt{3}$ the Debye mass. 

\paragraph{Variational problem.}
The authors of \rref{Arnold:2000dr} recast the linearized Boltzmann equation, $S^s(p) = (C\chi)^s(p)$ from \eref{eq:Boltz_eqn_chi}, as a variational problem.
Consider the functional \cite{Arnold:2000dr}
\begin{equation}
    \label{eq:Q_def}
	Q[\chi] = 
    \langle \chi, S \rangle 
    - \frac{1}{2} \big \langle \chi , (C\chi) \big\rangle 
    \com
\end{equation}
where $\langle \cdot, \cdot \rangle$ is an inner product, defined by 
\begin{equation}\label{eq:inner_product_def}
    \langle F, G\rangle = \frac{1}{T^3} \sum_s g^s \int \! \! \frac{\dd^3 \pvec}{(2\pi)^3} \, F^s(\pvec) \, G^s(\pvec) 
    \per
\end{equation}
The variational equations for the extrema of this functional are precisely the Boltzmann equations. 
Consequently, finding the solutions of the linearized Boltzmann equation is equivalent to finding $\chi_{\rm max}(p)$ that maximizes $Q[\chi]$, \ie{}, $\delta Q/\delta\chi^s|_{\chi_\mathrm{max}} = 0$. 
Once the maximum of the functional is found, $Q_\mathrm{max} \equiv Q[\chi_\mathrm{max}]$, the electrical conductivity can be calculated as \cite{Arnold:2000dr}
\begin{equation}
    \label{eq:sigma_from_Q}
    \sigma_\mathrm{em} = \frac{2}{3} Q_\mathrm{max} 
    \,.
\end{equation}

\paragraph{Dominant channels.}
An expression for the collision operator $(C\chi)^s(p)$, which appears in the linearized Boltzmann equation \pref{eq:Boltz_eqn_chi}, is given by \eref{eq:Cchi} in the appendix.  
We calculate the collision operator at tree-level by summing over the various two-to-two scattering channels.  
These channels consist of Compton scattering, fermion pair creation/annihilation, and fermion scattering with a photon exchange.  
In the remainder of this section, we implement the leading-log approximation by retaining only the channels that allow for an infrared (IR) enhancement, as in \rref{Arnold:2000dr}.  
These IR-enhanced contributions arise from two sets of channels:  set I. involves fermion scatterings with a soft photon exchange, and set II. involves Compton scattering and electron-positron annihilation.

\paragraph{Set I channels.}
For the fermion scattering diagrams, we consider the fermion momenta to be assigned as $(p,q)\to (p',q')$.
The integrand of the collision integral contains the square of the linear perturbations as (see \rref{Arnold:2000dr} for the full integral) 
\begin{equation}
    \label{eq:chi_C_chi_I}
    \big\langle \chi, (C\chi)_\mathrm{I.} \big\rangle \sim \sum_{f_1,f_2} \int [\dots] \Big[\big(\hat \pvec\,\chi^{f_1}(p)-\hat \pvec' \,\chi^{f_1}(p') \big) + \big(\hat \qvec\, \chi^{f_2}(q) - \hat \qvec'\, \chi^{f_2} (q') \big)\Big]^2 
    \com
\end{equation}
where $f_1$ and $f_2$ sum over both chiralities of the electrons and positrons participating in the scattering. 
For the leading-log result, we expand the squares in \pref{eq:chi_C_chi_I} in the soft photon momentum limit $|\kvec|\to 0$, where $\kvec = \pvec'-\pvec=\qvec-\qvec'$. 
For example, we have
\begin{equation}
    \label{eq:soft_photon_expansion_for_chi}
    \hat \pvec\,\chi^{f_1}(p) - \hat \pvec'\chi^{f_1}(p') = -\omega \, \hat \pvec \tfrac{\rd}{\rd p}\chi^{f_1}(p) + (\omega \, \hat \pvec - \kvec)\frac{\chi^{f_1}(p)}{p} + O(|\kvec|^2) \com
\end{equation}
where $\omega\simeq|\kvec|\cos\theta_{pk}$ with $\theta_{pk}$ denoting the angle between $\pvec$ and $\kvec$ \cite{Arnold:2000dr}. 
Performing the squares in \pref{eq:chi_C_chi_I} then results in terms that are quadratic in the distribution functions (or their derivatives) at either $p$ or $q$, and also cross terms that are mixing $\chi^{f_1}(p)$ with $\chi^{f_2}(q)$ (or their derivatives).
The latter are linear in the perturbations and sum to zero when considering a charge-neutral plasma that has  $\chi^{f}(p) = - \chi^{\bar f}(p)$, as explained in \rref{Arnold:2000dr}.
In our case, these mixed terms must be kept as, in general, they are non-zero when $\mu_V\neq 0$.
The result is 
\begin{equation}
    \label{eq:chi_C_I}
    \big\langle \chi, (C\chi)_\mathrm{I.} \big\rangle = \frac{e^4 L \,\zeta_D}{8\pi \,T^2} \left(\mathcal B[\chi]-\frac{1}{3\zeta_D}\mathcal I^2[\chi]\right)
    \com
\end{equation}
where $L=\ln(q_{\rm UV}/q_{\rm IR}) = \ln(T/m_D) \simeq \ln(1/e)$.\footnote{This is a leading-log approximation that misses both a constant factor and also the dependence on chemical potentials. However, for small chemical potentials this form captures the appropriate leading logarithmic order in the electromagnetic coupling $e$, and it is in this sense that we employ the leading-log approximation.}
The first term is the direct finite-density analogue of the terms obtained by the authors of \rref{Arnold:2000dr} that are non-vanishing even at $\mu_V=0$.
The second term $\propto \mathcal I^2$ is from the inter-species products of $\chi$'s in \eref{eq:chi_C_chi_I}.
The auxiliary functions are given by the integrals
\begin{align}
    \label{eq:aux_a_def}
    \zeta_D
    & = \frac{1}{T^3}\sum_{f} \int_0^\infty \frac{\rd p}{2\pi^2} \, p^2 w^f(p) 
    = \frac{m_D^2}{e^2T^2}
    \com \\
    \mathcal B[\chi] & 
    = T\sum_{f} \int_0^\infty \frac{\rd p}{2\pi^2} \, w^f(p) \Big[ p^2 \bigl( \tfrac{\dd}{\dd p} \chi^f(p) \bigr)^2 + 2 \chi^f(p)^2 \Big] \,,
    \\ \label{eq:fancy_I_def}
    \mathcal I[\chi] &= \frac{1}{T}\sum_{f} \int_0^\infty \frac{\rd p}{2\pi^2} \, p^2 w^f(p)\left[ \tfrac{\dd}{\dd p} \chi^f(p) + \frac{2}{p} \chi^f(p) \right] 
    \per
\end{align}
All definitions give dimensionless quantities. 
In the first line we introduced the photon Debye mass $m^2_D = e^2 T^2 ( 1/3 + \mu_V^2 / \pi^2T^2 + \mu_A^2 / \pi^2T^2 )$.\footnote{
Since $w^f(p)=-T\tfrac{\rd}{\rd p}\hat f^f(p)$, integration by parts gives $\zeta_D\propto \sum_f \int_0^\infty \rd p\, p \hat f^f(p)$, which is a sum over the HTL fermion bubbles giving the Debye mass squared \cite{Bellac:2011kqa}.
}
In the second and third lines, the derivatives of $\chi$'s appear due to the soft photon expansion in \eref{eq:soft_photon_expansion_for_chi} and are a direct consequence of the leading-log approximation.
As mentioned above, the third line corresponding to the mixed terms is linear in $\chi$'s, and consequently, it vanishes for a charge-neutral plasma.

\paragraph{Set II channels.}
The collision integral involving Compton scattering and electron-positron annihilation is simply the finite-density analogue of the result presented in \rref{Arnold:2000dr} without any additional terms that would vanish for a neutral plasma.
We obtain
\begin{equation}
    \label{eq:chi_C_II}
    \big\langle \chi, (C\chi)_\mathrm{II.} \big\rangle = \frac{1}{2\pi^2 T^3} \sum_{f} \int_0^\infty \rd p \, p^2 \, w^f(p) \, \Gamma^f(p) \big[ \chi^f(p) - \chi^\gamma(p) \big]^2
    \com
\end{equation}
where $\Gamma^f(p)$ is a fermion-photon-conversion relaxation rate given by 
\begin{equation}
    \label{eq:Gamma_def}
    \Gamma^f(p) = \frac{2\alpha m_f^2 L}{p} \big[ n_{\rm B}(p) + n_{\rm F}(\mu^f) \big] 
    \quad \text{with} \quad 
    m_f^2 = \frac{e^2}{8\pi^2} \big[ \pi^2 T^2 + (\mu^f)^2 \big]
    \per
\end{equation}
Here $m_f$ is the effective (thermal) mass of fermions and $n_{\rm B/F}(p)=[\exp(p/T)\mp 1]^{-1}$.

\paragraph{Variational equations.}
By summing the two sets of channels, the functional $Q[\chi]$ from \eref{eq:Q_def} is expressed as 
\begin{equation}
    \label{eq:Q_chi_full}
	Q[\chi] = 
    \langle \chi, S \rangle 
    - \frac{1}{2} \big \langle \chi , (C\chi)_\mathrm{I.} \big\rangle 
    - \frac{1}{2} \big \langle \chi , (C\chi)_\mathrm{II.} \big\rangle 
    \per
\end{equation}
With the functional fully defined by the integrals above, the extremization of $Q[\chi]$ is done numerically.

The variational method was introduced in \rref{Arnold:2000dr} to facilitate the numerical finding of the solution without having to solve the integro-differential equations.
Nevertheless, to make contact with the literature, particularly with \rref{Huang:2013iia}, it is also instructive to find the Boltzmann equations by varying \eref{eq:Q_chi_full}.
We are looking for a stationary point of the functional $Q[\chi]$ under variations of the five functions $\chi^s(p)$ for $s \in \{e_R, \bar{e}_R, e_L, \bar{e}_L, \gamma \}$.  

First, note that $Q[\chi]$ is independent of the derivatives of the photon \chinames $\chi^\gamma(p)$.  
Thus, the corresponding variation of $Q[\chi]$ gives an algebraic equation for $\chi^\gamma(p)$: 
\begin{equation}
    \frac{n_\mathrm{em}}{\mathcal{E} + \mathcal{P}} \, p = \frac{1}{2 T w^\gamma(p)}\sum_{f} w^f(p) \, \Gamma^f(p) \, \big[ \chi^{\gamma}(p) - \chi^f(p) \big] 
    \per
\end{equation}
Solving for $\chi^\gamma(p)$ allows us to express the photon's \chiname in terms of the fermions' \chinames as
\begin{equation}
	\label{eq:chi_photons_fixed}
	\chi^{\gamma}(p) = 
    \biggl[ \sum_{f} w^f(p) \, \Gamma^f(p) \biggr]^{-1} \ 
    \biggl[ \sum_{f} w^f(p) \, \Gamma^f(p) \, \chi^f(p) + 2 T w^\gamma(p) \, \frac{n_\mathrm{em}}{\mathcal{E} + \mathcal{P}} \, p \biggr] 
    \per
\end{equation}
For a charge neutral plasma, $\chi^{f}(p) = - \chi^{\bar f}(p)$ and $n_\mathrm{em} = 0$, so the photon's \chiname vanishes $\chi^\gamma(p) = 0$.
For a charged plasma, $\chi^\gamma(p)$ is nonzero.  

Second, varying $Q[\chi]$ with respect to the fermions' \chinames $\chi^f(p)$ results in
\begin{equation}
	\label{eq:variational_eq_fermions}
	-q_V^f e + \frac{n_\mathrm{em}}{\mathcal{E} + \mathcal{P}}p = \frac{e^4 L T\,\zeta_D}{8\pi} \left[
	\mathcal{D}[\chi^f](p) - \frac{\mathcal I[\chi]}{3T^3 \, \zeta_D} \big[1-2\hat{f}^f(p)\big]
	\right] + \frac{\Gamma^f(p)}{T}\big[\chi^f(p) - \chi^\gamma(p)\big] \,,
\end{equation}
where $\chi^\gamma(p)$ is understood to be given by \eref{eq:chi_photons_fixed} and we introduced the differential operator 
\begin{equation}
	\mathcal{D}[\chi^f](p) = - \tfrac{\dd^2}{\dd p^2} \chi^{f}(p) - \left( \frac{2}{p} - \frac{1 - 2 \hat{f}^f(p)}{T} \right) \tfrac{\dd}{\dd p} \chi^{f}(p) + \frac{2}{p^2} \chi^{f}(p) 
    \com
\end{equation}
which is the $\ell=1$ radial part of a weighted momentum-space Laplacian describing diffusion and drift due to soft momentum transfers. 
In \eref{eq:variational_eq_fermions}, $\mathcal{D}[\chi^f]$ involves derivatives of $\chi^f(p)$ only, but $\mathcal I[\chi]$, defined in \eref{eq:fancy_I_def}, involves integrals over all $\chi^f(p)$. 
We see that the resulting Boltzmann equations form a coupled set of integro-differential equations for the fermion \chinames $\chi^f(p)$.
The photon equation is instead algebraic at each momentum: the leading-log approximation reduces the Set II channels to local fermion–photon conversion terms, while photons have no Set I Coulomb-scattering contribution in QED.
Note that for a charge-neutral plasma $\mathcal I[\chi]=0$ and $\chi^\gamma=0$; thus the Boltzmann equations reduce to decoupled differential equations for $\chi^f(p)$.

\paragraph{Comparison with literature.}
To compare with the results of \rref{Huang:2013iia}, we introduce charge-normalized fermion \chinames as $\psi^f = -\chi^f / (q_V^f e T)$. 
Linearity gives
\begin{equation}
    \frac{\mathcal{D}[\chi^f](p)}{q_V^f e T} = - \mathcal{D}[\psi^f](p) 
    \qquad \text{and} \qquad 
    \frac{\mathcal I[\chi]}{q_V^f e T} = -q_V^f \tilde{\mathcal{I}}[\psi] 
    \per
\end{equation}
Then, from \eref{eq:variational_eq_fermions} we obtain 
\begin{equation}
    \label{eq:final_result_comparison_HL}
    1 \RiceBlue{\, - \, \frac{1}{q_V^f} \frac{n_V}{\mathcal{E} + \mathcal{P}} p} = \frac{e^4 LT \,\zeta_D}{8\pi} \biggl[ \mathcal{D}[\psi^f](p) \RiceBlue{ \, - \, \frac{q_V^f \tilde{\mathcal{I}}[\psi]}{3 T^3 \,\zeta_D} \, \big[ 1 - 2 \hat{f}^f(p) \big]} \biggr] 
    + \Gamma^f(p) \biggl[ \psi^f(p) \RiceBlue{ \, + \, \frac{\chi_\gamma(p)}{q_V^f e T}} \biggr]
    \per
\end{equation}
The highlighted \RiceBlue{blue terms} are vanishing when considering a charge-neutral plasma.
In comparison with eq.~(15) of \rref{Huang:2013iia}, we find that our \eref{eq:final_result_comparison_HL} differs only in these blue-highlighted terms, while the definitions of the non-highlighted functions are the same even at finite chemical potential.\footnote{We note that there seems to be a typo in eq.~(15) of \rref{Huang:2013iia} as they have $n_{\rm F}(|\mu^f|)$ instead of $n_{\rm F}(\mu^f)$ in their version of $\Gamma_{f}(p)$ given in our \eref{eq:Gamma_def}.}
The highlighted terms are crucial to maintain the self-consistency of the Boltzmann equations at non-zero densities: (i) those on the right-hand side are required for the collision operator to be momentum-conserving, while (ii) that on the left-hand side allows for the equation to be consistent with a non-zero charge density.

\paragraph{Conductivities.}
We solve the constrained variational problem of $Q[\chi]$ in \eqref{eq:Q_chi_full} on the subspace of functions satisfying the Landau condition, using the numerical method described in \rref{Arnold:2000dr} and also detailed in appendix~\ref{app:numerical}.
We find the electrical conductivity for small chemical potentials $\mu\ll T$ is given by $\sigma_\mathrm{em} = -e \sigma_V$ where: 
\ba{\label{eq:sigmaV_LLA_fixed}
    \sigma_V = - \frac{T}{e^3 \ln e^{-1}} \biggl[
    15.6964 
    + 7.7593 \; \frac{\mu_A^2}{T^2} 
    \RiceBlue{\, - \, 2.0397} \; \frac{\mu_V^2}{T^2} 
    + O(\mu^4/T^4) 
    \biggr] 
    \com
}
which should be compared with \eref{eq:HL_sigV}.  
We find that the coefficient of the $\mu_V^2$ term is negative, indicating that a larger electric charge (in magnitude) leads to a smaller electrical conductivity (closer to zero) when the plasma is close to neutrality.

Following \rref{Arnold:2000dr}, we also derive a less accurate, analytical expression by writing $\chi^f(p) = A^f q_V^f p / T$ and varying the amplitudes $A^f$ to maximize $Q$. 
The resultant elementary integrals may be evaluated exactly, and we find 
\ba{\label{eq:sigmaV_LLA_closed_form}
    \sigma_V \big|_{\mu_V = 0}
    = 
    - \frac{T}{e^3 \ln e^{-1}} \, 
    \bigg[ \, 
    \underbrace{ \, \frac{12^4 \, \zeta(3)^2}{3 \pi^5 + 32 \pi^3} \, }_{\ \approx \ 15.6849} 
    + \underbrace{ \, c_A \, }_{\ \approx \ 7.7687} \frac{\mu_A^2}{T^2} 
    + O(\mu_A^4/T^4) 
    \biggr] 
    \com
}
where the $O(\mu^0)$ term matches \rref{Arnold:2000dr}, and where the coefficient of $\mu_A^2$ is 
\ba{
    c_A 
    = \frac{64}{\pi^7 ( 3\pi^2 + 32)^3}
    \Bigl[ \; 
    & 4 \pi^8 \bigl( 3\pi^2 + 32 \bigr)^2
    \; + \; 
    432 \, \pi^4 \bigl( 9\pi^4 - 32^2 \bigr) \ln 2 \; \zeta(3)
    \\ & 
    + 243 \bigl[ 3\pi^8 - 100 \pi^6 - 2176 \pi^4 - 8192 \pi^2 + 196608 (\ln 2)^2 \bigr] \zeta(3)^2
    \nonumber \\ & 
    + 26873856 \, \ln 2 \; \zeta(3)^3
    \; + \; 3779136 \, \zeta(3)^4
    \; \Bigr]
    \per \nonumber
}
It is possible to derive a coefficient for $\mu_V^2$ in this way, but it was found to be too large by a factor of $\approx 2$, and not worth reporting here.  
The difficulty is that the $\mu_V$ response is sourced along the boost zero mode, and the signal is entirely in the shape departure from $\chi \propto p$, which is not captured by the ansatz $\chi^f(p) \approx q_V^f p / T$.  

In addition to the electrical conductivity, one can also determine the axial conductivity coefficient $\sigma_A$, first defined in \eref{eq:intr}, as the coefficient connecting the incoherent axial current and the electric field strength. 
Subsequently, we expressed it in the Landau frame as an integral over the \chinames $\chi^s(p)$ in \eref{eq:sigma_from_chi}.
Following the same method, we obtain for small chemical potentials: 
\begin{equation}\label{eq:sigmaA_LLA_fixed}
    \sigma_A = -\frac{T}{e^3\ln e^{-1}}\biggl[ 
    \RiceBlue{\, 10.7009 \,} \frac{\mu_V\mu_A}{T^2} 
    + O(\mu^4/T^4) 
    \biggr] \per
\end{equation}
Comparing with \eref{eq:HL_sigA}, we find a significant decrease (about 50\%) in the leading coefficient. 

\paragraph{Discussion.}
Our calculation extends the leading-log treatment of \rref{Arnold:2000dr} by (i) retaining the inter-species collision terms $\mathcal I^2$ required by momentum conservation, including the non-zero photon response $\chi^\gamma(p)$, and (ii) accounting for bulk acceleration through a momentum-subtracted source. 
We extract the vector and axial conductivities from the corresponding incoherent currents, which coincide with the dissipative currents in the Landau frame.
We reproduce the neutral electrical conductivity of \rrefs{Arnold:2000dr,Huang:2013iia} and also the quadratic axial-chemical-potential correction of \rref{Huang:2013iia} to the electrical conductivity at \(\mu_V=0\).
At nonzero electric charge density ($\mu_V \neq 0$), however, the electric field accelerates the plasma, so a bare stationary source is no longer compatible with momentum conservation.
Moreover, the charge-conjugation cancellations observed by \rref{Arnold:2000dr} in a neutral plasma no longer apply here, and the omitted inter-species terms are needed to preserve the common-boost zero mode of the collision operator.
These discrepancies cannot be removed by a hydrodynamic frame choice.
Our calculation consequently yields different coefficients for both the vector-density correction to the electrical conductivity and the mixed vector–axial contribution to the axial conductivity.
Both of these results are in agreement with the simple calculation presented in \sref{sec:relax} using the relaxation time approximation, where the conductivities $\sigma_{V/A}$ were found to be reduced for finite charge densities due to the bulk acceleration of the plasma \pref{eq:sigmaV_sigmaA_RTA}. 

\section{Numerical results} 
\label{sec:numerical}

In this section, we present our results for the vector conductivity $\sigma_V = \sigma_\mathrm{em}/(-e)$ that enters Ohm's Law, and for the axial vector conductivity $\sigma_A$ that enters the chiral electric separation effect.  
We illustrate their dependencies on the electromagnetic coupling $e$, the plasma temperature $T$, the vector charge chemical potential $\mu_V = \mu_\mathrm{em}/(-e)$, and the axial vector charge conductivity $\mu_A$.  
We present our main results, which were derived by solving the linearized Boltzmann equation using the numerical methods outlined in \aref{app:numerical}, and we compare our numerical results with analytical expressions derived using the relaxation time approximation and the leading-log approximation.  
We compare three different methods for implementing thermal effects: static pole shift (SPS), hard thermal loop resummation for soft photon propagators (HTL-$\gamma$), and hard thermal loop resummation for photon and fermion propagators (HTL-$\gamma/e$).  
Error bars show the numerical convergence of the solution (quadrature and basis truncation); see \aref{app:numerical}. 
Unless otherwise noted, we take $e = \sqrt{4\pi\alpha} \approx 0.302822$ corresponding to $\alpha=1/137.036$. 

\subsection{Vector charge conductivity $\sigma_V$ versus electromagnetic coupling $e$}

\begin{figure}[t]
\centering
\includegraphics[width=\textwidth]{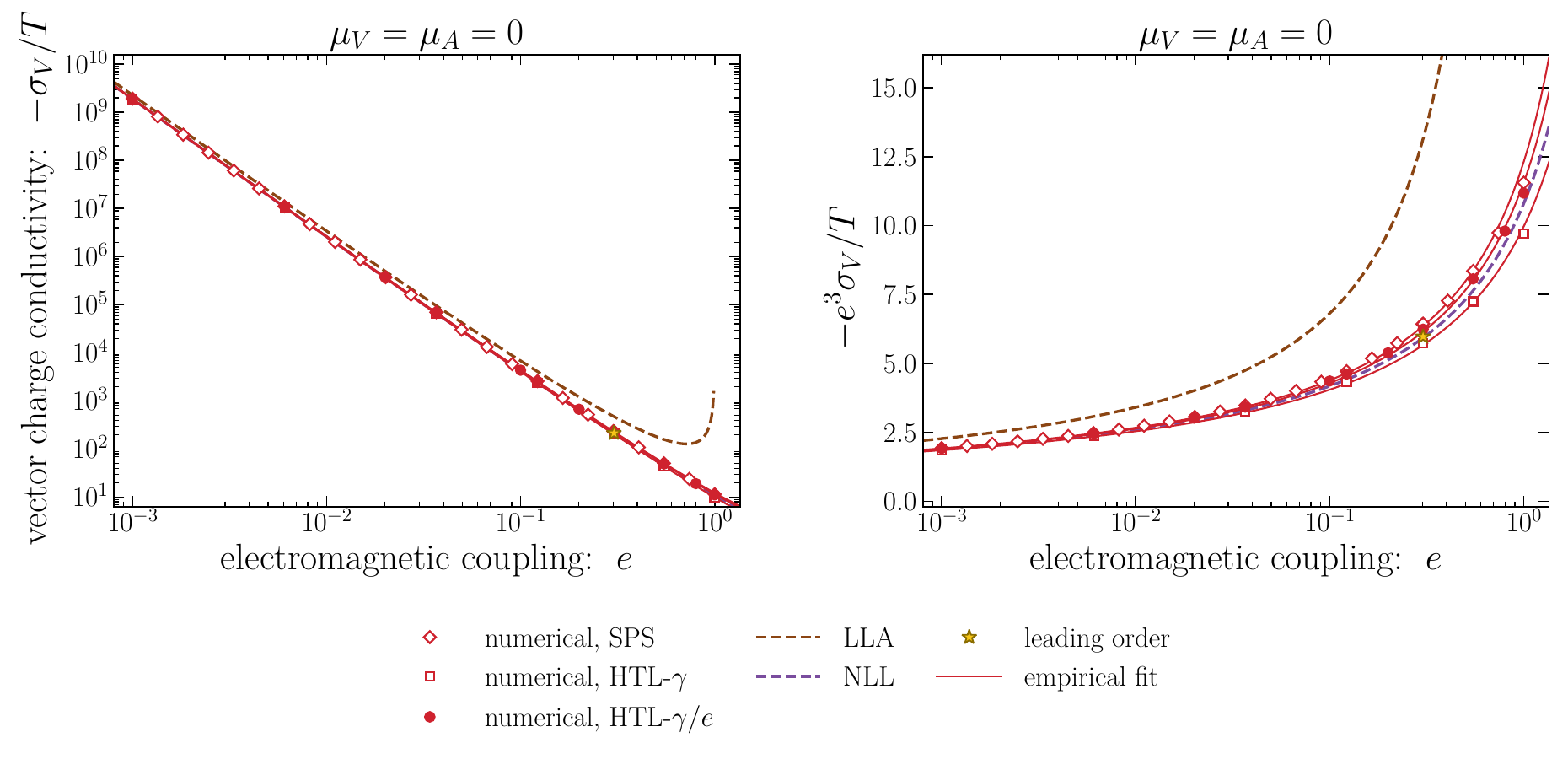}
\caption{\label{fig:sigmaV_vs_e}
Vector charge conductivity $\sigma_V = \sigma_\mathrm{em}/(-e)$ as a function of electromagnetic coupling $e$, at $\mu_V = \mu_A = 0$.  We present our numerical result with the static pole shift (SPS) method (red dots), the leading-log approximation (LLA) at small $\mu$ \pref{eq:sigmaV_LLA_fixed} (brown dashed), the next-to-leading-log approximation \pref{eq:AMY2_sigV} (purple dashed), the full leading-order result \cite{Arnold:2003zc} (yellow star), and an empirical fitting function \pref{eq:sigmaV_vs_e_empirical} (thin red).  
}
\end{figure}

The two panels of \fref{fig:sigmaV_vs_e} show $-\sigma_V/T$ and $- e^3 \sigma_V / T$ for $T = 1$, $\mu_V = 0$, $\mu_A = 0$, and across a range of values for the electromagnetic coupling $e$.  
The three numerical methods agree to within $\approx 10\%$ of one another across the full range of couplings shown.  
The conductivity is observed to decrease monotonically toward larger values of $e$. 
The leading-log approximation and the next-to-leading-log approximation become increasingly reliable toward small $e$, but at the physical coupling $e \approx 0.303$, they differ from the numerical results by $\approx 100\%$ and $\approx 5\%$, as $\log(e^{-1})\approx 1.19$ is not much larger than $1$.   
If one needs an accurate prediction for the electrical conductivity, $\sigma_\mathrm{em} = - e \sigma_V$, 
one may use the empirical fitting function:
\ba{\tag{\ref{eq:sigmaV_vs_e_empirical}}
	\sigma_V \bigr|_{\mu_V = \mu_A = 0} 
    = - \frac{C \, T}{e^3 \bigl( \ln e^{-1} + H \bigr)} 
}
with $C = 15.6964$ and $H = 1.2749$ (SPS), $1.5751$ (HTL-$\gamma$), and $1.3576$ (HTL-$\gamma/e$). 
which agrees with our numerical result to within $7\%$ across the full range shown on the figure.  
Note that the next-to-leading-log approximation \pref{eq:AMY2_sigV} has the same form as our empirical fitting function, since $\ln m_\ast/m_D \approx \ln e^{-1} + 1.4535$. 
Whereas the leading-log approximation captures soft and small-angle scattering, the parameter $H$ captures hard and large-angle scattering.

\subsection{Vector charge conductivity $\sigma_V$ versus chiral chemical potential $\mu_A$}
\label{sec:muAresults}

\begin{figure}[t]
\centering
\includegraphics[width=\textwidth]{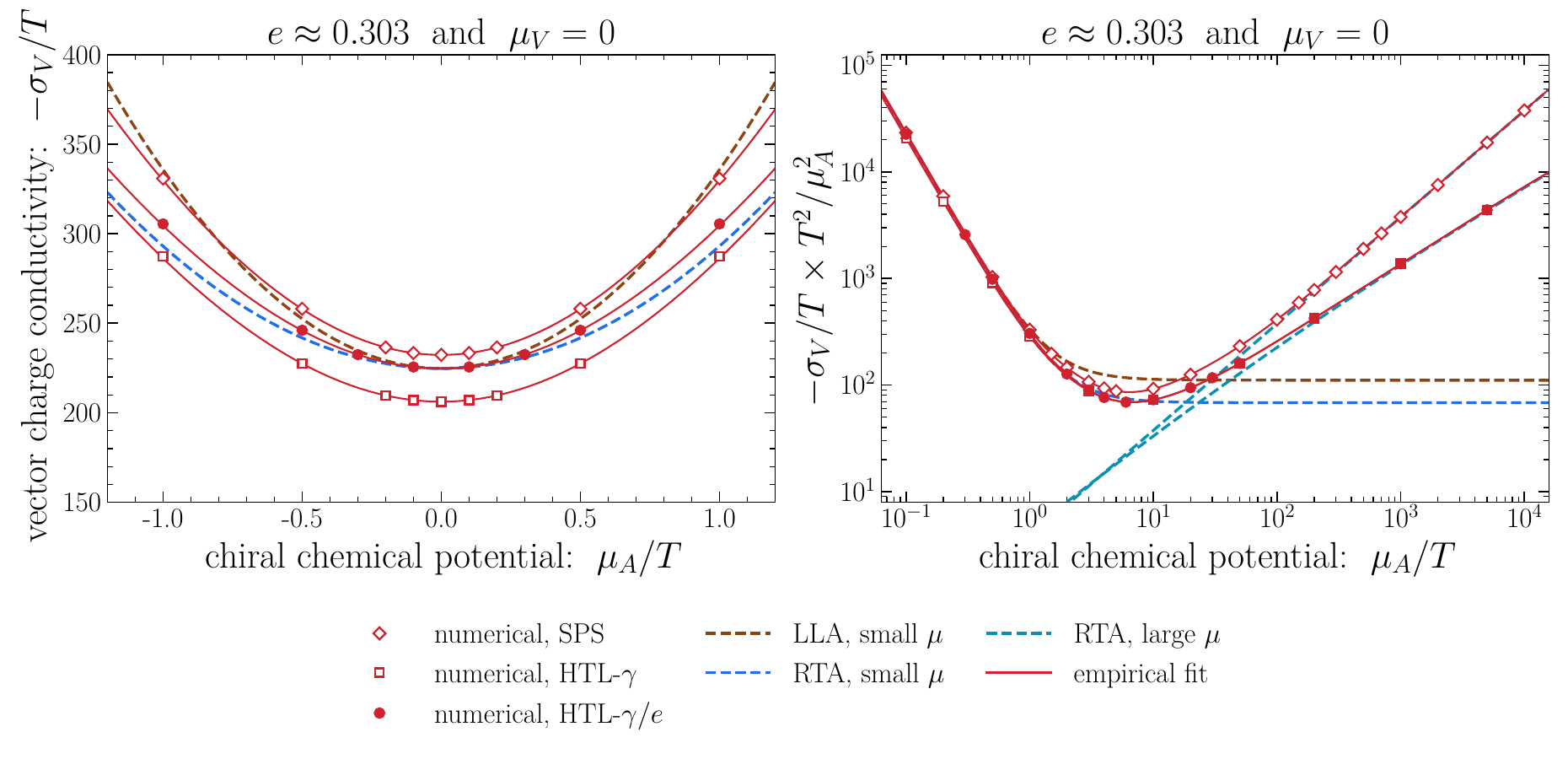}
\caption{\label{fig:sigmaV_vs_muA}
Vector charge conductivity $\sigma_V = \sigma_\mathrm{em}/(-e)$ as a function of chiral chemical potential $\mu_A$, at $T = 1$, $\mu_V = 0$, and $e \approx 0.303$ .  We present our numerical result with the static pole shift (SPS) method (red dots), the leading-log approximation (LLA) at small $\mu$ \pref{eq:sigmaV_LLA_fixed} (brown dashed), the relaxation time approximation (RTA) at small $\mu$ \pref{eq:sigmaV_RTA_small_mu} (blue dashed), the RTA at large $\mu$ \pref{eq:sigmaV_RTA_large_mu} (cyan dashed), and an empirical fitting function \pref{eq:sigmaV_vs_muA_empirical} (thin red).  Error bars show the numerical convergence of the solution (quadrature and basis truncation) and are smaller than the plotting symbols.  
}
\end{figure}

The two panels of \fref{fig:sigmaV_vs_muA} show $-\sigma_V/T$ and $-\sigma_V/T \times T^2 / \mu_A^2$ for 
$\mu_V = 0$, and $e \approx 0.303$ across a range of chiral chemical potential $\mu_A$.  
We observe that the numerically computed $\sigma_A$ is even in $\mu_A$, as expected from invariance under parity $\mathsf{P}$, and it rises monotonically with increasing $|\mu_A|$.  
In order to compare the numerical results with the small-$\mu$ relaxation time approximation and the leading-log approximation, we apply a $\mu$-independent multiplicative rescaling to both approximations so that they coincide with ``numerical, HTL-$\gamma/e$'' at $\mu_A = 0$.  
This rescaling is applied to account for the inapplicability of the LLA at the physical coupling $e \approx 0.303$, as remarked in the discussion of \fref{fig:sigmaV_vs_e}.  
Both the numerical results and the approximations display the same rise $\propto \mu_A^2$ as the chiral chemical potential grows from zero and remains small, $|\mu_A|/T \ll 1$.  
Comparing the numerical result with the large-$\mu$ relaxation time approximation, we observe that they both rise as $|\mu_A|^3$ 
as the chiral chemical potential grows $|\mu_A|/T \gg 1$.  
If one needs an accurate prediction for the electrical conductivity, $\sigma_\mathrm{em} = - e \sigma_V$, at the physical coupling $e \approx 0.303$, one may use the empirical fitting function in \eref{eq:sigmaV_vs_muA_empirical}.

Why is the electrical conductivity $\sigma_\mathrm{em} = (-e) \sigma_V$ larger in a chiral plasma? 
As we increase $|\mu_A|$ from zero at fixed $\mu_V = 0$, the electric charge of the system remains equal to zero since $n_\mathrm{em} \propto \mu_V$, but the net density of electrons/positrons in the system increases:
\begin{equation}
	\sum_{s \in \{e_R, \bar{e}_R, e_L, \bar{e}_L \}} n^s 
	= \frac{3 \zeta(3)}{\pi^2} T^3 \biggl[ 
    1 
    + \underbrace{\frac{\ln 4}{3 \zeta(3)}}_{\ \approx \ 0.384} \Bigl( \frac{\mu_A}{T} \Bigr)^2 
    + \underbrace{\frac{1}{72 \zeta(3)}}_{\ \approx \ 0.0116} \Bigl( \frac{\mu_A}{T} \Bigr)^4 
    + O(\mu_A^6/T^6) 
    \biggr] 
    \com
\end{equation}
thus increasing the number of charge carriers. 
So when an electric field is applied, the resultant electric current is larger. 
Since the conductivity is the proportionality constant between the electric field and the electric current, we can see how a nonzero $\mu_A$ results in a larger conductivity. 
For a degenerate plasma with $|\mu_A|/T \gg 1$, the number density saturates to $\sum_s n^s \propto |\mu_A|^3$.  
Then the relaxation time approximation gives $\sigma_V \propto \tau n / |\mu_A|$ from \eref{eq:sigmaV_RTA_large_mu} where the relaxation time is $\tau \propto |\mu_A|$ (SPS) or $\tau \propto |\mu_A|^{2/3}$ (HTL) from \eref{eq:momentum_stop_time}, which together imply $\sigma_V \propto |\mu_A|^3$ (SPS) or $|\mu_A|^{8/3}$ (HTL).

\subsection{Vector charge conductivity $\sigma_V$ versus vector chemical potential $\mu_V$}
\label{sec:sigmaV_vs_muV}

\begin{figure}[t]
\centering
\includegraphics[width=\textwidth]{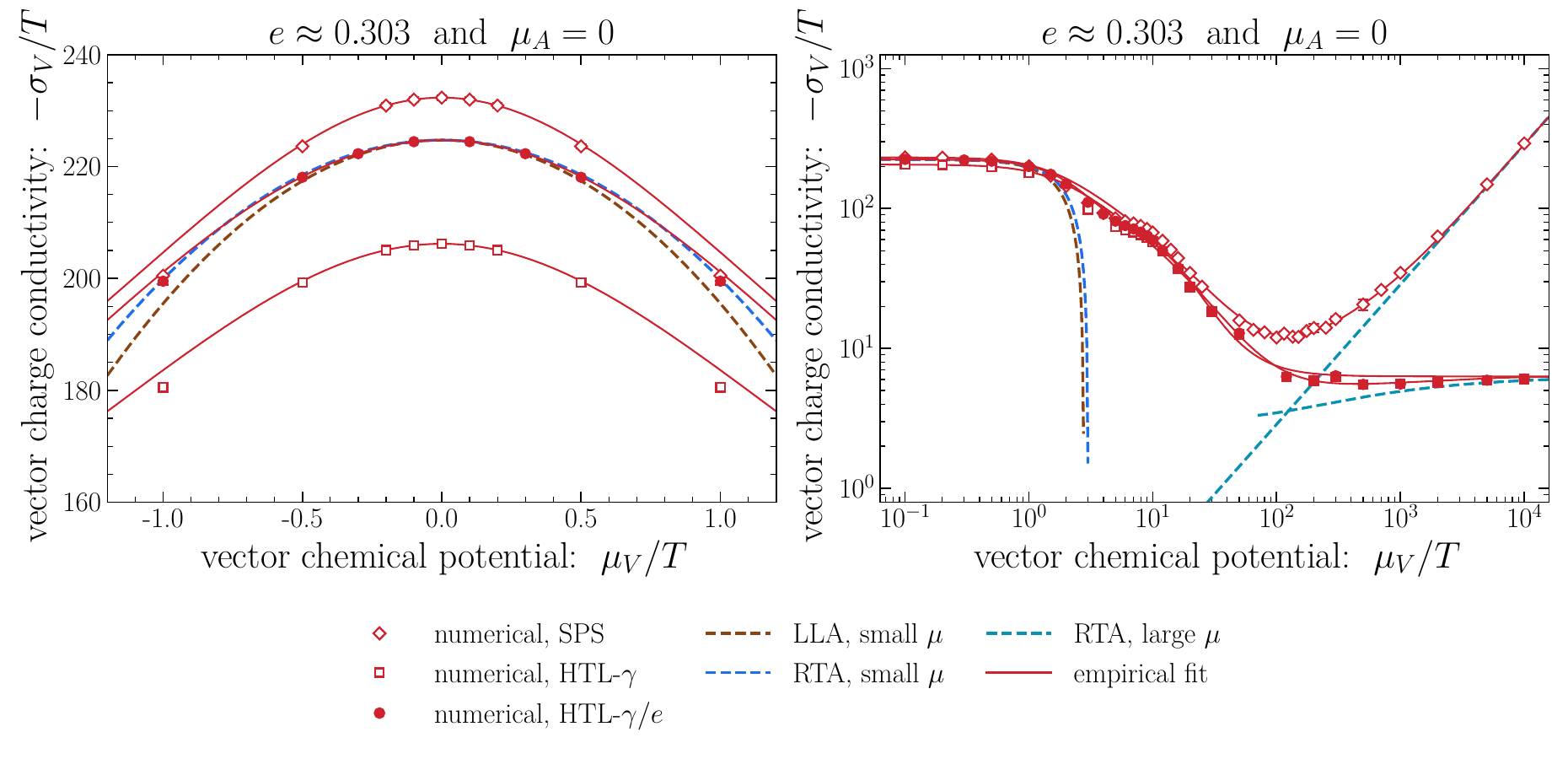}
\caption{\label{fig:sigmaV_vs_muV}
Vector charge conductivity $\sigma_V = \sigma_\mathrm{em}/(-e)$ as a function of vector chemical potential $\mu_V$, at $\mu_A = 0$ and $e \approx 0.303$ .  We compare our numerical result (red dots) with the leading-log approximation \pref{eq:sigmaV_LLA_fixed} (brown dashed), the small-$\mu$ relaxation time approximation \pref{eq:sigmaV_RTA_small_mu} (blue dashed), the large-$\mu$ relaxation time approximation \pref{eq:sigmaV_RTA_large_mu} (cyan dashed), and an empirical fitting function \pref{eq:sigmaV_vs_muV_empirical} (thin red).
}
\end{figure}

The two panels of \fref{fig:sigmaV_vs_muV} show $-\sigma_V/T$ for $\mu_A = 0$ and $e \approx 0.303$  across a range of vector chemical potential $\mu_V$.  
We observe that $\sigma_V$ is even in $\mu_V$, as expected from invariance under charge conjugation $\mathsf{C}$.  
We find that increasing $\mu_V$ from zero leads to a reduction in the conductivity.  
In the non-degenerate regime ($\mu_V \ll T$), the observed reduction is in good agreement with our analytical computations, and the figure also shows our (multiplicatively rescaled) relaxation time and leading-log approximation results.  
Comparing the three methods for implementing thermal effects: for $|\mu_V|/T \lesssim 1$ they are in good agreement, and for $|\mu_V|/T \gtrsim 100$ the SPS method diverges from the two HTL methods, which are comparable. 
In all three cases, the large $\mu$ behavior is captured by the relaxation time approximation. 
Among the three methods, ``numerical, HTL-$\gamma/e$'' is the most reliable; we illustrate the SPS method's results in order to highlight its error at large $\mu_V/T$.  
If one needs an accurate prediction for the electrical conductivity, $\sigma_\mathrm{em} = - e \sigma_V$, at the physical coupling $e \approx 0.303$, one may use the empirical fitting function in \eref{eq:sigmaV_vs_muV_empirical}.

Careful inspection of the right panel reveals a subtle shoulder at $\mu_V/T \approx 5$, a steepening at $\mu_V/T \approx 20$, and a pronounced bend at $\mu_V/T \sim 100$.  
The shoulder is the thermal crossover: as $\mu_V/T$ becomes larger than $\approx 1$, the plasma transitions into the degenerate regime.  
A precise fiducial value may be derived from the RTA formula \pref{eq:sigmaV_RTA}, which has a local minimum at $\mu_V/T = (11/15)^{1/4} \pi \approx 2.9$. 
The steepening is the Debye screening crossover:  as $m_D/T$ becomes larger than $\approx 1$, the Coulomb log enhancement $\ln(T/m_D)$ from soft scattering is lost. 
Equating $m_D \approx e \mu_V / \pi$ with temperature gives $\mu_V/T \approx \pi/e \approx 10.37$.  
At around the same point, the Compton scattering channels (e.g., $e_R + \gamma \to e_R + \gamma$) become negligible in comparison with the M\o{}ller scatterings  (e.g., $e_R + e_R \to e_R + e_R$), which dominate at large $\mu_V$ because the fermion densities grow as $|\mu_V|^3$ while the photon density does not.  
The bend is the transition between the falling branch, in which hard scatterings dominate, and the rising branch, in which degenerate scatterings are described well by the RTA. 

\subsection{Axial vector charge conductivity $\sigma_A$ versus chemical potential}
\label{sec:CESE}

\begin{figure}[t]
\centering
\includegraphics[width=\textwidth]{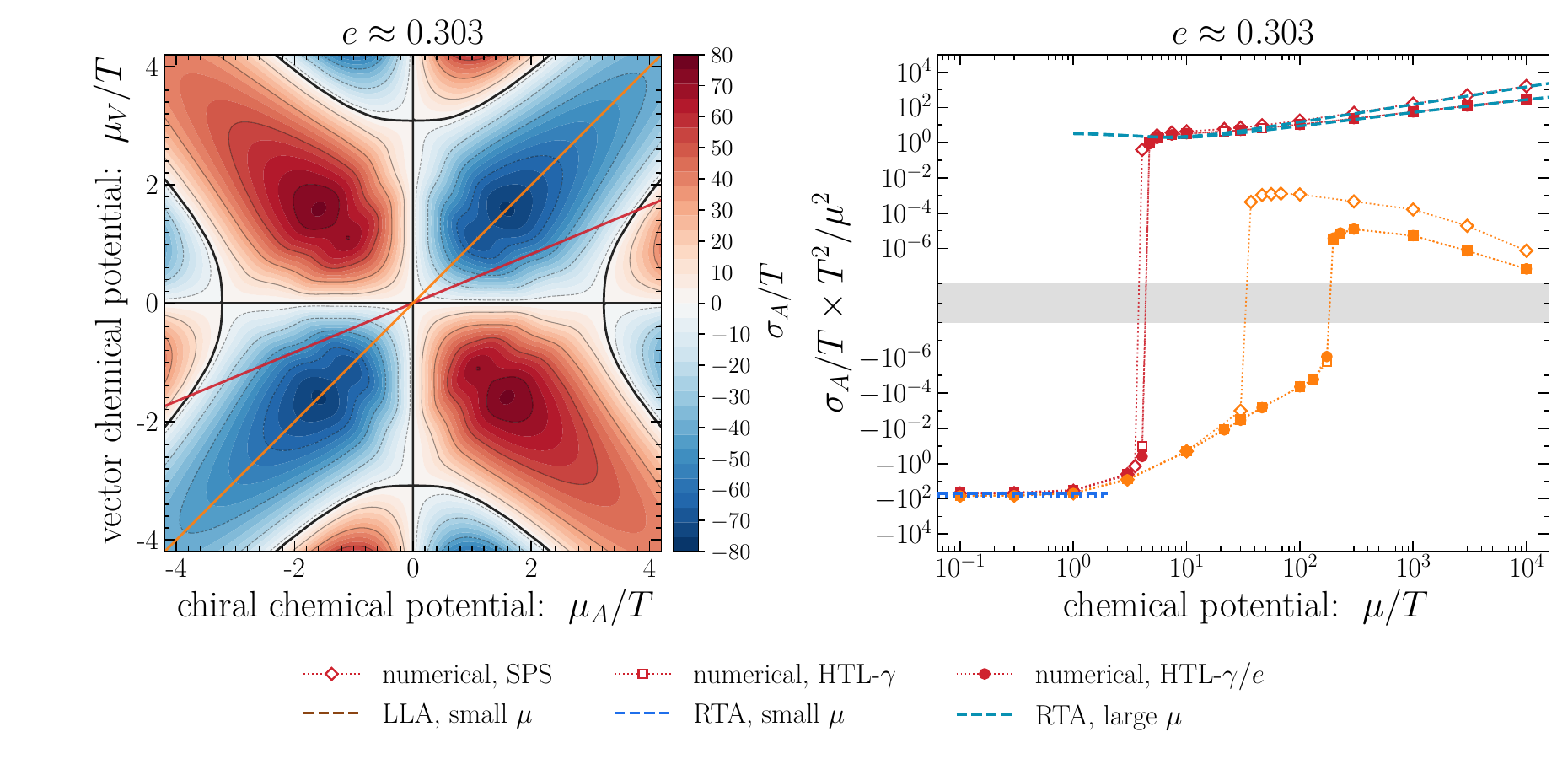}
\caption{\label{fig:sigmaA_vs_mu}
Axial vector charge conductivity $\sigma_A$ as a function of axial vector chemical potential $\mu_A = \mu \, \cos\theta$, vector chemical potential $\mu_V = \mu \, \sin\theta$, at temperature $T = 1$ and $e \approx 0.303$.  We show several values of $\theta$ and vary $\mu$, which traces out rays in the $(\mu_A, \mu_V)$ plane.  We compare our numerical result (red dots) with the leading-log approximation \pref{eq:sigmaA_LLA_fixed} (brown dashed), the small-$\mu$ relaxation time approximation \pref{eq:sigmaA_RTA_small_mu} (blue dashed), and the large-$\mu$ relaxation time approximation \pref{eq:sigmaA_RTA_large_mu} (cyan dashed).  
}
\end{figure}

The two panels of \fref{fig:sigmaA_vs_mu} show the axial vector charge conductivity $\sigma_A/T$ for $e \approx 0.303$  across a range of values for the 
axial and vector chemical potentials which we parametrize here as $\mu_A = \mu \cos\theta$ and $\mu_V = \mu \sin\theta$. 
From the left panel, we observe that $\sigma_A$ vanishes for $\mu_A = 0$ or $\mu_V = 0$ ($\theta = 0 \, \mathrm{mod} \, \pi/2$), it is odd under $\mu_V \to -\mu_V$ with $\mu_A$ fixed (reflections about $\theta = 0,\pi$), and it is odd under $\mu_A \to - \mu_A$ with $\mu_V$ fixed (reflections about $\theta = \pi/2, 3\pi/2$).  
Furthermore, to leading order at small chemical potential it is approximately even under $\mu_A \leftrightarrow \mu_V$ (reflections about $\theta = \pi/4, 5\pi/4$), but this symmetry is not exact, and it breaks down at large $\mu$.  

On the right panel we plot $\sigma_A$ along two rays of the left panel where $\theta = \pi/8$ (red) and $\pi/4$ (orange).  
At $\mu = 0$, the conductivity vanishes $\sigma_A = 0$ and for small $\mu/T \ll 1$, it scales as $\sigma_A \propto - \mu^2$.  
Along both rays, the conductivity has a zero crossing and becomes positive for large $\mu$.  
For the $\theta = \pi/8$ ray (red), the large-$\mu$ behavior of the numerical computations is in very good agreement with the RTA (cyan-dashed).  
However the $\theta = \pi/4$ ray (orange), which corresponds to $\mu_V = \mu_A$, is the conductivity in a nondegenerate plasma since $\mu_L = \mu_V - \mu_A = 0$.  
Our calculation of the RTA relaxation time $\tau$ is inapplicable in a nondegenerate plasma, since it assumed $T \ll m_D \ll |\mu_R|, |\mu_L|$.  
This is why we don't compare the $\theta = \pi/4$ numerical results with the RTA.  

\section{Conclusion}
\label{sec:conc}

In this paper, we calculated how the vector and axial vector conductivities, $\sigma_V = \sigma_\mathrm{em}/(-e)$ and $\sigma_A$, depend on the vector and axial vector chemical potentials, $\mu_V$ and $\mu_A$, in a relativistic electron-positron plasma. 
In sections \ref{sec:hydro}-\ref{sec:conductivities}, we established the framework of hydrodynamics and kinetic theory, following the approach of AMY \cite{Arnold:2000dr,Arnold:2003zc}. 
Using this framework, we calculate the conductivities using the relaxation time approximation (\sref{sec:relax}), the leading-log approximation (\sref{sec:leading_log}), and numerical methods (\sref{sec:numerical}).  
We solved the linearized Boltzmann equations numerically to find perturbations of the equilibrium one-particle phase space distribution functions, which were then used to calculate the conductivities.

In our system, as we are allowing for a charged plasma ($\mu_V \neq 0$ implies $n_\mathrm{em} \neq 0$), the electric field induces a bulk acceleration.
This acceleration requires us to extend our derivation of the conductivity from the one presented in AMY \cite{Arnold:2000dr,Arnold:2003zc}. 
First, since our system has non-zero electric charge, there exists an ambiguity in to how to define the rest frame of the plasma. 
As the Landau condition imposes that the plasma does not have any energy flux, we use the Landau condition to define the rest frame of the system and thus the acceleration of the plasma from the electric field. 
Second, as the acceleration in the Landau frame is non-zero, we gain an additional term in the Boltzmann equation that AMY is able to neglect.
The effect of this term on the perturbations from equilibrium is similar to that of a force proportional to the electric field. 
As a result, the acceleration induced by a non-zero local charge qualitatively impacts $\sigma_V$ and $\sigma_A$ (see below).

The figures in \sref{sec:numerical} show how $\sigma_V$ and $\sigma_A$ vary with electric charge $e$, temperature $T$, vector chemical potential $\mu_V$, and axial chemical potential $\mu_A$.
\begin{itemize}
    \item For small $\mu_A/T$, we find that $\sigma_V \sim \# T + \# \mu_A^2 / T$, where the positive coefficients are in agreement with values previously reported in the literature. 
    We observe this behavior since, for small $\mu_A/T$, the conductivity can be thought of as scaling proportionally to $\tau n / T$, where the time between scatterings $\tau \propto T^{-1}$, and the number of charge carriers scales like $n \sim \# T^3 + \# T\mu_A^2 $.
    \item At large $\mu_A/T$ (and $T\ll e\mu_A$), we find $\sigma_V \propto \mu_A^{8/3}$, which is in agreement with the scaling found in earlier works for a QCD plasma. 
    We expect this behavior since, for large $\mu_A/T$, the conductivity scales like $\tau n / \mu_A$, where now $\tau \propto \mu_A^{2/3}$ due to transverse polarization screening and $n\propto \mu_A^3$ due to the degeneracy of the system.
    \item For small $\mu_V/T$, we find  $\sigma_V \sim \# T - \# \mu_V^2/T$,
    with a flipped sign for the $\mu_V$ dependence in comparison with values previously reported in the literature.
    The sign flip arises from separating dissipative conduction from the convective current associated with bulk acceleration. 
    Landau matching implements this separation, producing a negative contribution to the quadratic density dependence of the electrical conductivity, as illustrated using the relaxation time approximation in \sref{sec:relax}.
    In the QED calculation, finite-density scatterings contribute as well (highlighted terms on the right-hand side of \eref{eq:final_result_comparison_HL}), shifting the coefficient of $\mu_V^2/T$ term in $\sigma_V$ towards positive values; nevertheless, in our specific model the coefficient remains negative. 
    We expect this result since, for small $\mu_V/T$, when $\mu_V$ increases the overlap between the motion of the vector current density and energy current density overlap, resulting in the Landau condition reducing the vector conductivity. 
    \item At large $\mu_V/T$, we find $\sigma_V \propto \mu_V^0$.
    We expect this scaling for large $\mu_V$ because of the following argument. 
    First, we note that the fermions contributing to dissipative transports occupy a shell of width $T$ around the Fermi surface $p\simeq |\mu_V|$.
    Here, the electric and energy-momentum current densities are nearly overlapping; the surviving momentum-orthogonal dissipative response occurs due to corrections from the finite width of the Fermi surface and is suppressed by $T^2/\mu_V^2$.
    However, at the same time, the density of states grows with the area of the Fermi surface $\propto\mu_V^2$. 
    As a result, $\sigma_{V}\sim e\tau \times [\mu_V^2]\times[T^2/\mu_V^2] \sim -e\,\tau \,T^2$, where $\tau\sim T^{-1}$ and is independent of $\mu_V$.
\end{itemize}
In addition, we provide empirical fitting functions that a reader may use to numerically evaluate these conductivities across a range of couplings and chemical potentials.

The physical system that we study, a charged and chiral plasma, may be used to describe the phenomena occurring in a variety of natural environments. 
Such calculations may be of interest to those studying the very early universe. 
For example, as the magnetic diffusivity scales like $\sigma_\mathrm{em}^{-1}$, if there existed a large chemical potential at one point in the cosmic history, the conductivity's dependence on the chemical potentials may modify the development and subsequent evolution of primordial magnetic fields \cite{Durrer:2013pga}.
In addition, our calculations for the conductivity in the presence of $\mu_V\neq 0$ may be of interest in a system like pulsars, as the Goldreich-Julian model predicts the magnetosphere develops a net local electric charge \cite{Goldreich1969}.
Our research may also be applicable to those studying collisions in a quark-gluon plasma in the presence of an axial or vector chemical potential \cite{Blaizot:2001nr,Liao:2014ava}. 
In addition, the large $\mu$ behavior may be of interest in a degenerate system such as a neutron star \cite{Heiselberg:1993cr,Shovkovy:2002kv}.
An important parameter there is the thermal conductivity $\kappa$ (see, \eg{}, \cite{Shternin:2006uq}), which is related to our electric conductivity in the degenerate limit $\mu_V\gg T$ and $\mu_A=0$ via $\sigma_{\rm em}\simeq T(e n_V/\mathcal H)^2\kappa$ \cite{Davison:2015taa}. 

We have been following AMY's approach to calculate conductivities, but they also calculate other transport coefficients, namely shear viscosity and diffusion coefficients.
A potential direction for future work is to calculate how these other transport coefficients depend on the chemical potentials, as we have done here for the conductivities. 
Similarly, AMY provided leading-log conductivities for an arbitrary number of leptons and quarks, and one can similarly generalize our calculation.

\acknowledgments
We are grateful to Igor Shovkovy for illuminating discussions.  
This material is based upon work supported (in part: B.A. and A.J.L.) by the National Science Foundation under Grant No.~PHY-2412797.  
This research was supported by the Deutsche Forschungsgemeinschaft (DFG, German Research Foundation) under Germany’s Excellence Strategy– EXC 2121 “Quantum Universe”– 390833306.
This research was funded (in part: K.S.) by the Excellence Programme of the Hungarian Ministry of Culture and Innovation grant number TKP2021-NKTA-64 and by the Hungarian Scientific Research Fund grant number PD-146527.

\begin{appendix}

\section{Collision operator}
\label{app:collision_operator}

This appendix presents the formulas that define the collision operators $(Cf)^s(p)$ and $(C\chi)^s(p)$ that appear in the Boltzmann equation.  
The collision operator is constructed from the squared matrix elements for 2-to-2 scattering reactions, which we enumerate below.  
We discuss our treatment of thermal effects, which regulates infrared-divergent integrals.  

\subsection{2-to-2 scattering}
\label{sub:2to2}

In this section, we enumerate all possible two-to-two scattering reactions among  the five particle species $\{e_R,e_L,\bar e_R,\bar e_L,\gamma\}$.  
For each reaction, we present the squared matrix element $\underline{|\mathcal{M}|^2}$, which is summed over the helicity of any external photons.  
These squared matrix elements are exact at $O(e^4)$, corresponding to tree-level Feynman diagrams in massless QED.

We use the notation $A(\pvec_a, s_a) + B(\pvec_b, s_b) \to C(\pvec_1, s_1) + D(\pvec_2, s_2)$ to denote the 2-to-2 scattering reaction in which a particle of species $A$ with 3-momentum $\pvec_a$ and helicity $s_a$ is incident on a particle of species $B$ with 3-momentum $\pvec_b$ and helicity $s_b$, and they recoil into a particle of species $C$ with 3-momentum $\pvec_1$ and helicity $s_1$ and a particle of species $D$ with 3-momentum $\pvec_2$ and helicity $s_2$.  
Each of the particles is on-shell and massless, so for instance $p_a^\mu = (E_a, \pvec_a)$ with $E_a = E_A(\pvec_a)$ and $E_A(\pvec) = |\pvec|$.  
We define the Lorentz-invariant Mandelstam variables 
\begin{equation}
	s=(p_a+p_b)^2 \com \qquad 
	t=(p_a-p_1)^2 \com \qquad \text{and} \qquad 
	u=(p_a-p_2)^2 \per
\end{equation}
The conservation of 4-momentum imposes the constraint $p_a^\mu + p_b^\mu = p_1^\mu + p_2^\mu$.
Since we take the electron/positron mass to equal zero, the Mandelstam variables are related by $s+t+u=0$.  
We denote the Lorentz-invariant matrix element in several equivalent ways: 
\begin{equation}
	\mathcal{M}_{AB \to CD} 
	= \mathcal{M}_{AB \to CD}(\pvec_a, s_a; \, \pvec_b, s_b; \, \pvec_1, s_1; \, \pvec_2, s_2)
	= \mathcal{M}_{AB \to CD}(s, t, u; s_a, s_b, s_1, s_2) 
	\per
\end{equation}
For incident and recoiling fermions (\ie{}, $e_R$, $\bar{e}_R$, $e_L$, and $\bar{e}_L$), the particle's helicity is fixed by its chirality and cannot be varied independently; see \eref{eq:charges}.  
For incident and recoiling photons (\ie{}, $\gamma$), two helicities are possible, and they correspond to different matrix elements.  
However, since we only care to calculate the conductivities, we sum over these helicities after squaring the matrix element.  
We define the squared matrix element by 
\begin{equation}
	\underline{|\mathcal{M}_{AB \to CD}|^2} = \sum_{\text{photon helicity}} |\mathcal{M}_{AB \to CD}|^2 
	\com
\end{equation}
where we sum (but do not average!) over the helicities of any incident and recoiling photons.  

\subsection{Scattering channels}
\label{sec:channels}

The following equations enumerate the two-to-two scattering channels and provide expressions for their photon-helicity-summed squared matrix elements.  
\begin{subequations}\label{eq:Msq}
\ba{
    & \textbf{Compton scattering} \label{eq:Msq_Compton} \\ 
    & e_R+\gamma \to \gamma + e_R 
    \ , \quad 
    e_L+\gamma \to \gamma + e_L
    \ , \quad 
    \nonumber \\ & 
    \bar{e}_R+\gamma \to \gamma + \bar{e}_R
    \ , \quad 
    \bar{e}_L+\gamma \to \gamma + \bar{e}_L
    \nonumber \\ & \quad \Rightarrow \quad 
    \underline{|\mathcal{M}|^2} = -4e^4 \biggl( \frac{t}{s} + \frac{s}{t} \biggr) 
    \nonumber \com 
}
\ba{
    & \textbf{Pair creation / annihilation} \label{eq:Msq_Pair} \\ 
    & e_R + \bar{e}_R\to\gamma + \gamma 
    \ , \quad 
    e_L + \bar{e}_L\to\gamma + \gamma 
    \ , \quad 
    \nonumber \\ & 
    \gamma + \gamma \to e_R + \bar{e}_R 
    \ , \quad 
    \gamma + \gamma \to e_L + \bar{e}_L 
    \nonumber \\ & \quad \Rightarrow \quad 
	\underline{|\mathcal{M}|^2} = 4 e^4 \biggl( \frac{u}{t} + \frac{t}{u} \biggr)
	\nonumber \com 
}
\ba{
    & \textbf{Bhabha scattering (matched chirality)} \label{eq:Msq_Bhabha_1} \\ 
    & e_R + \bar{e}_R \to e_R + \bar{e}_R 
    \ , \quad 
    e_L + \bar{e}_L \to e_L + \bar{e}_L 
    \nonumber \\ & \quad \Rightarrow \quad 
	\underline{|\mathcal{M}|^2} = 4e^4 \biggl( \frac{u}{s} + \frac{u}{t} \biggr)^2 
	\nonumber \com 
}
\ba{
    & \textbf{Bhabha scattering (mismatched chirality)} \label{eq:Msq_Bhabha_2} \\ 
    & e_R + \bar{e}_L \to e_R + \bar{e}_L 
    \ , \quad 
    e_L + \bar{e}_R \to e_L + \bar{e}_R
    \nonumber \\ & \quad \Rightarrow \quad 
	\underline{|\mathcal{M}|^2} = 4e^4\,\frac{s^2}{t^2} 
	\nonumber \com 
}
\ba{
    & \textbf{Bhabha scattering (swapped chirality)} \label{eq:Msq_Bhabha_3} \\
    & e_R+\bar e_R\to e_L+\bar e_L 
    \ , \quad 
    e_L+\bar e_L\to e_R+\bar e_R
    \nonumber \\ & \quad \Rightarrow \quad 
	\underline{|\mathcal{M}|^2} = 4e^4\,\frac{t^2}{s^2} 
	\nonumber \com 
}
\ba{
    & \textbf{M{\o}ller scattering (matched chirality)} \label{eq:Msq_Moller_1} \\
    & e_R+e_R\to e_R+e_R
    \ , \quad 
    e_L+e_L\to e_L+e_L
    \ , \quad 
    \nonumber \\ & 
    \bar e_R+\bar e_R\to\bar e_R+\bar e_R
    \ , \quad 
    \bar e_L+\bar e_L\to\bar e_L+\bar e_L
    \nonumber \\ & \quad \Rightarrow \quad 
	\underline{|\mathcal{M}|^2} = 4e^4 \biggl( \frac{s}{t} + \frac{s}{u} \biggr)^2 
	\nonumber \com 
}
\ba{
    & \textbf{M{\o}ller scattering (mismatched chirality)} \label{eq:Msq_Moller_2} \\
    & e_R+e_L\to e_R+e_L 
    \ , \quad 
    \bar e_R+\bar e_L\to\bar e_R+\bar e_L
    \nonumber \\ & \quad \Rightarrow \quad 
    \underline{|\mathcal{M}|^2} = 4e^4\,\frac{u^2}{t^2} 
	\nonumber \per
}
\end{subequations}
Recall that the expressions for $\underline{|\mathcal{M}|^2}$ have been summed over the helicity of any incident or recoiling photons, but not summed over the helicity of the fermions.  

\subsection{Medium effects}
\label{sec:thermal}

Infrared divergences are present in massless QED, where they arise from the soft/collinear regimes in phase space and loop momentum integrals.  
The divergences are absent in massive QED, where the electron/positron mass enters to regulate would-be divergences.  
In this work we consider massless QED at finite temperature, where the divergences are instead regulated by medium effects: interactions of the photon and charged particles with the ambient plasma modify their propagators, acting like an effective mass.  
In this section we describe how we account for these thermal mass corrections in our calculation of the collision operators.  

\paragraph{Photon thermal mass.}
In a charged and chiral plasma of massless electrons/positrons, the photon's effective mass arises from interactions with the fermions.  
It is given by \cite{Weldon:1982bn,Blaizot:2001nr,Carignano:2018thu}
\begin{equation}\label{eq:mDsq}
	m_D^2 
	= \frac{e^2 T^2}{3} + \frac{e^2 \mu_V^2}{\pi^2} + \frac{e^2 \mu_A^2}{\pi^2} + O(e^4) 
	\com
\end{equation}
which extends the familiar Debye mass $e^2 T^2 / 3$ to nonzero $\mu_V$ and $\mu_A$.  
This relation is leading-order in $e$, but it holds to all orders in $\mu_V$ and $\mu_A$; it is not a small-$\mu$ approximation.

\paragraph{Fermion thermal mass.}
The charged fermions acquire thermal masses due to their interactions with the photons.  
For fermions of species $s$, the effective mass is given by \cite{Weldon:1982bn,Kapusta:2007xjq,Jiang:2014ura,Duari:2025iah}
\begin{equation}\label{eq:fermion_mass}
	(m_F^s)^2
	= \frac{e^2 T^2}{8} + \frac{e^2 \, (\mu^s)^2}{8 \pi^2} + O(e^4) 
    \qquad \text{for} \qquad 
    s \in \{ e_R, \bar{e}_R, e_L, \bar{e}_L \}
	\per
\end{equation}
These relations are leading-order in $e$, but exact in $\mu_V$ and $\mu_A$.  
Recall that $\mu^s = q_V^s \mu_V + q_A^s \mu_A$ and the charge assignments appear in \eref{eq:charges}. 
It follows that $\mathsf{CP}$-conjugate particles have the same thermal mass, \ie{} 
\bsa{eq:mRsq_mLsq}{
    (m_F^s)^2 & = m_R^2 \quad \text{for} \quad s \in \{ e_R, \bar{e}_R \}
    \quad \text{and} \quad 
    m_R^2 = \frac{e^2 T^2}{8} + \frac{e^2 \, (\mu_V + \mu_A)^2}{8 \pi^2} + O(e^4) 
     \\ 
    (m_F^s)^2 & = m_L^2 \quad \text{for} \quad s \in \{ e_L, \bar{e}_L \}
    \quad \text{and} \quad 
    m_L^2 = \frac{e^2 T^2}{8} + \frac{e^2 \, (\mu_V - \mu_A)^2}{8 \pi^2} + O(e^4) 
    \com
}
for any $\mu_V$ and $\mu_A$.  

\paragraph{Static pole shift (SPS) method.}
The simplest method for implementing medium effects entails making minor corrections to the squared matrix elements in \sref{sec:channels}.  
Each of the matrix elements contains factors of $1/s$, $1/t$, or $1/u$ that arise from photon or fermion propagators.  
For a $t$-channel graph, we implement thermal corrections by replacing \cite{Baym:1990uj,Blaizot:2001nr}
\bes{\label{eq:SPS_method}
    \frac{1}{t} \to \begin{cases} 
    1 / (t - m_D^2) & , \quad \text{photon propagator} \\ 
    1 / (t - m_R^2) & , \quad \text{$e_R/\bar{e}_R$ propagator} \\ 
    1 / (t - m_L^2) & , \quad \text{$e_L/\bar{e}_L$ propagator} 
    \end{cases} 
    \per
}
For a $u$-channel graph, replacements take the same form; and for an $s$-channel graph, no replacements are made since there is no IR divergence. 
We refer to this treatment of the thermal effects as the \emph{static pole shift method}, since the propagators' poles are displaced by frequency- and momentum-independent constants.  
Using the replacements in \eref{eq:SPS_method} along with the thermal masses in \erefs{eq:mDsq}{eq:mRsq_mLsq} generalizes the approach adopted in \rref{Arnold:2003zc} to allow for nonzero $\mu_V$ and $\mu_A$. 
However, a known limitation of applying this approach to the photon propagator is that it impacts both the photon's transverse (magnetic) and longitudinal (electric) polarization modes, whereas only electric fields are screened in a plasma \cite{Baym:1990uj,Heiselberg:1993cr}.   
For this reason, we also consider the photon's full hard thermal loop resummation. 

\paragraph{Photon thermal self-energy.}
In a charged and chiral plasma, the photon's polarization tensor $\pi_{\mu\nu}(K)$ and its propagator $G_{\mu\nu}(K)$ take the form \cite{Weldon:1982aq}\footnote{
We adopt \rref{Weldon:1982aq}'s conventions for the basis tensors, $P_{\mu\nu}$ and $Q_{\mu\nu}$, and we extend to include the parity odd tensor $R_{\mu\nu}$ from \rref{Son:2012zy}.  In summary, $P_{\mu\nu} = \tilde{\eta}_{\mu\nu} + \tilde{K}_\mu \tilde{K}_\nu / k^2$, $R_{\mu\nu}(K) = \frac{\ii}{k} \epsilon_{\mu\nu\alpha\beta} K^{\alpha} u^{\beta}$, and $Q_{\mu\nu} = - (k^2 / K \cdot K) (u_\mu + \omega \tilde{K}_\mu / k^2) (u_\nu + \omega \tilde{K}_\nu / k^2)$ where $\tilde{\eta}_{\mu\nu} = \eta_{\mu\nu} - u_\mu u_\nu$ and $\tilde{K}_\mu = K_\mu - \omega u_\mu$.  
}
\ba{
    \label{eq:photon_polarization_tensor}
    \pi_{\mu\nu} & = \pi_T \, P_{\mu\nu} + \pi_P \, R_{\mu\nu} + \pi_L \, Q_{\mu\nu} \\ 
    \label{eq:photon_propagator}
    G_{\mu\nu} & = -\sum_{h=\pm} \frac{P^{h}_{\mu\nu}}{K\cdot K-\pi_T-h\,\pi_P}\;-\;\frac{Q_{\mu\nu}}{K\cdot K-\pi_L}\;-\;\xi\frac{K_\mu K_\nu}{(K\cdot K)^2} 
    \;,
}
where $\pi_T(k,\omega)$, $\pi_P(k,\omega)$, and $\pi_L(k,\omega)$ are the transverse, axial, and longitudinal polarization functions; where $P_{\mu\nu}(K)$, $R_{\mu\nu}(K)$, and $Q_{\mu\nu}(K)$ are the transverse, axial, and longitudinal basis tensors; where $P_{\mu\nu}^{h} = \tfrac{1}{2} \bigl( P_{\mu\nu} + h \, R_{\mu\nu} \bigr)$ for the two photon helicities $h = \pm$; 
and where $\omega = K \cdot u$ and $k = \sqrt{\omega^2 - K \cdot K}$.  
The propagator also depends on the gauge parameter $\xi$, which has $\xi=0$ in the Landau gauge, but the HTL method \pref{eq:HTL_method} is independent of $\xi$.  
Our numerical implementation evaluates the equivalent Coulomb-gauge form of Eqs.~(A8)--(A12) of \rref{Arnold:2003zc}, in which the longitudinal polarization function is $\Pi_{00} = \pi_L / (1 - \omega^2 / k^2)$.  
The real parts of the polarization functions are given by \rrefs{Carignano:2018thu,DuariPhoton,AkamatsuYamamoto}, adapted to our notation 
\bsa{eq:photon_selfenergy}{
	\pi_T & = m_D^2 \frac{\omega^2}{2k^2} \, \biggl[ 1 + \biggl( \frac{k}{2 \omega} - \frac{\omega}{2 k} \biggr) \, \biggl( \ln \frac{k + \omega}{k - \omega} - \ii \pi \biggr) \, \biggr] \\ 
	\pi_L & = m_D^2 \frac{k^2 - \omega^2}{k^2} \, \biggl[ 1 - \frac{\omega}{2k} \, \biggl( \ln \frac{k + \omega}{k - \omega} - \ii \pi \biggr) \, \biggr] \\ 
    \pi_P & = \frac{e^2\mu_A}{2\pi^2}\,\frac{k^2 - \omega^2}{k} \biggl[ 1 - \frac{\omega}{2k} \biggl( \ln \frac{k + \omega}{k - \omega} - \ii \pi \biggr) \, \biggr] 
    \;.
}
For $t$- and $u$-channel diagrams, $K \cdot K \leq 0$ and $k > \omega$ although $\omega$ may be negative.  
Note that $\pi_T \sim \omega^2 / k^2 \to 0$ vanishes as $\omega \to 0$ while $\pi_L \to m_D^2$ and $\pi_P \to e^2 \mu_A k / 2\pi^2$ do not vanish.  
The longitudinal (electric) modes are therefore screened statically, with $1/(k^2 + m_D^2)$ replacing the Coulomb propagator, whereas the transverse (magnetic) modes are not screened at zero frequency; they are screened only dynamically, $\pi_T \to m_D^2/2$ on the light cone $\omega \to k$.  
The parity-odd polarization function $\pi_P \propto \mu_A$ is only nonzero in a chiral plasma.  

\paragraph{Hard thermal loop (HTL) method.}
For $t$- or $u$-channel photon exchange, one may exploit the fact that soft photon exchange between hard particles is spin-independent at leading order.  
Separating the infrared-sensitive matrix elements into a scalar-like piece plus an infrared-safe spin-dependent remainder, only the former need to be recomputed with the thermal self-energy.  
First we use $s+t+u=0$ to write the Bhahba and M\o{}ller matrix elements \pref{eq:Msq} as \cite{Arnold:2003zc} 
\bsa{eq:Msq_decomposition}{
    \tfrac{1}{e^4} |\mathcal{M}|^2_{\rm Bh,\,mat} 
    & = \tfrac{(s-u)^2}{t^2} + \tfrac{2(s-u)}{t} + 1 
      + \tfrac{8u^2}{st} + \tfrac{4u^2}{s^2} \\ 
    \tfrac{1}{e^4} |\mathcal{M}|^2_{\rm Bh,\,mis} 
    & = \tfrac{(s-u)^2}{t^2} - \tfrac{2(s-u)}{t} + 1 \\ 
    \tfrac{1}{e^4} |\mathcal{M}|^2_{\text{M\o,\,mat}} 
    & = \tfrac{(s-u)^2}{t^2} + \tfrac{(s-t)^2}{u^2} 
      - \tfrac{2(s-u)}{t} - \tfrac{2(s-t)}{u} + 2 + \tfrac{8s^2}{tu} \\ 
    \tfrac{1}{e^4} |\mathcal{M}|^2_{\text{M\o,\,mis}} 
    & = \tfrac{(s-u)^2}{t^2} + \tfrac{2(s-u)}{t} + 1 
    \per
}
Then we implement the HTL method with these replacements in the photon propagators: 
\bsa{eq:HTL_method}{
    \frac{(s-u)^2}{t^2} 
    & \to 
    \bigl| G^{\mu\nu}(\mathcal{Q}) \mathcal{P}_\mu \mathcal{K}_\nu \bigr|^2 
    \com \qquad 
    \mathcal{Q} = P - P' \com \quad 
    \mathcal{P} = P + P' \com \quad 
    \mathcal{K} = K + K' \\ 
    \frac{(s-t)^2}{u^2} 
    & \to 
    \bigl| G^{\mu\nu}(\mathcal{Q}) \mathcal{P}_\mu \mathcal{K}_\nu \bigr|^2 
    \com \qquad 
    \mathcal{Q} = P - K' \com \quad 
    \mathcal{P} = P + K' \com \quad 
    \mathcal{K} = K + P' 
	\com
}
along with the replacements from \eref{eq:SPS_method} in the remaining space-like photon propagators and in the fermion propagators.
Here $P$ and $K$ are the incoming momenta of the two fermion lines and $P'$ and $K'$ the outgoing ones, with $P + K = P' + K'$. 
The exchanged momentum is $\mathcal{Q}$, with $\mathcal{Q} \cdot \mathcal{Q} = t$ or $u$ in the two channels, and $G^{\mu\nu}$ is the retarded HTL-resummed propagator from \eref{eq:photon_propagator}.
Carrying out the sum over helicities in \eref{eq:photon_propagator}, we find that 
\begin{equation}\label{eq:htl_contraction}
	G^{\mu\nu}(\mathcal{Q}) \mathcal{P}_\mu \mathcal{K}_\nu 
	= - \frac{(\mathcal{Q} \cdot \mathcal{Q} - \pi_T) \, J_T + \pi_P \, J_P}
	{(\mathcal{Q} \cdot \mathcal{Q} - \pi_T)^2 - \pi_P^2} 
	- \frac{J_L}{\mathcal{Q} \cdot \mathcal{Q} - \pi_L} 
	\com
\end{equation}
where $J_T = \mathcal{P}^\mu P_{\mu\nu} \mathcal{K}^\nu$, $J_P = \mathcal{P}^\mu R_{\mu\nu} \mathcal{K}^\nu$, and $J_L = \mathcal{P}^\mu Q_{\mu\nu} \mathcal{K}^\nu$.  
The gauge-dependent term in the photon propagator vanishes in the contraction; since the external states are massless and on shell, the currents are transverse to the exchanged momentum $\mathcal{Q} \cdot \mathcal{P} = \mathcal{Q} \cdot \mathcal{K} = 0$. 

\paragraph{Comparing the two methods.}
\Eref{eq:htl_contraction} makes the relation to the static pole shift transparent.  
Setting $\pi_T = \pi_L = m_D^2$ and $\pi_P = 0$ gives the two parity-even projections a common denominator.  
For instance, the $t$-channel has 
\begin{equation}\label{eq:htl_sps_limit}
	\frac{(s-u)^2}{t^2} 
    \xrightarrow{\text{HTL}}
    \bigl| G^{\mu\nu}(\mathcal{Q}) \mathcal{P}_\mu \mathcal{K}_\nu \bigr|^2 
	\Bigr|_{\pi_T = \pi_L = m_D^2, \, \pi_P = 0}
	= \frac{(J_T + J_L)^2}{(t - m_D^2)^2} 
	= \frac{(s-u)^2}{(t - m_D^2)^2} 
	\com
\end{equation}
which is exactly the replacement generated by \eref{eq:SPS_method}.  
The SPS method is therefore the special case of the HTL method in which both parity-even polarization functions are replaced by $m_D^2$.  
Generally, the HTL method differs in that $\pi_T \neq \pi_L$ and both depend on $\omega$ and $k$.

\paragraph{Simplification.}
Finally note that $J_T$ and $J_L$ are real, whereas $J_P = \ii \, \mathrm{Im}\,J_P$ is imaginary.  
Taking the polarization functions real for the moment, \eref{eq:htl_contraction} gives 
\begin{equation}\label{eq:htl_piP_quadratic}
	\bigl| G^{\mu\nu} \mathcal{P}_\mu \mathcal{K}_\nu \bigr|^2 
	= \biggl[ \frac{J_T}{\mathcal{Q} \cdot \mathcal{Q} - \pi_T - \frac{\pi_P^2}{\mathcal{Q} \cdot \mathcal{Q} - \pi_T}} 
	+ \frac{J_L}{\mathcal{Q} \cdot \mathcal{Q} - \pi_L} \biggr]^2 
	+ \biggl[ \frac{\pi_P \, \mathrm{Im}\,J_P}{(\mathcal{Q} \cdot \mathcal{Q} - \pi_T)^2 - \pi_P^2} \biggr]^2 
	\per
\end{equation}
There is no interference between the parity-odd polarization function $\pi_P$ and the parity-even polarization functions: the parity-odd sector first enters the collision integral at $O(\pi_P^2)$.  
Since $\pi_P / \pi_L = (e^2 \mu_A / 2\pi^2) \, q / m_D^2$ is $O(e)$ at the soft scale $q \sim m_D$, the parity-odd term in \eref{eq:htl_piP_quadratic} is an $O(e^2)$ correction.  
We have implemented $\pi_P$ and verified this directly: it reduces both $\sigma_V$ and $\sigma_A$ by less than $3\%$ over $1 \leq \mu/T \leq 300$ -- far below the difference between the SPS and HTL methods.  
We therefore set $\pi_P = 0$ when implementing \eref{eq:HTL_method}.

\paragraph{Fermion thermal self-energy.}
In a charged and chiral plasma, the electron/positron self-energy $\Sigma(K)$ and propagator $S(K)$ take the form \cite{Weldon:1982bn,Duari:2025iah}
\ba{
    \label{eq:fermion_self_energy}
    \Sigma 
    & = - C_V \, \slashed{K} - M_V \, \slashed{u} - C_A \, \slashed{K} \gamma_5 - M_A \, \slashed{u} \gamma_5 \\
    & = - \bigl( C_R \, \slashed{K} + M_R \, \slashed{u} \bigr) \, P_R - \bigl( C_L \, \slashed{K} + M_L \, \slashed{u} \bigr) \, P_L \nn 
    \label{eq:fermion_propagator}
    S & = \frac{\ii}{\slashed{K} - \Sigma}
    \;,
}
where the various $c_a(k,\omega)$ and $\mu_a(k,\omega)$ are the self-energy structure functions.  
They are related by $C_R = C_V + C_A$, $C_L = C_V - C_A$, $M_R = M_V + M_A$, and $M_L = M_V - M_A$.  
In the HTL approximation, these functions are given by \cite{Duari:2025iah}
\bsa{eq:fermion_selfenergy}{
	C_R & = m_R^2 \, \frac{1}{k^2} \biggl[ 1 - \frac{\omega}{2k} \, \biggl( \ln \frac{k + \omega}{k - \omega} - \ii \pi \biggr) \, \biggr]
    \\
	C_L & = m_L^2 \, \frac{1}{k^2} \biggl[ 1 - \frac{\omega}{2k} \, \biggl( \ln \frac{k + \omega}{k - \omega} - \ii \pi \biggr) \, \biggr]
	\\
	M_R & = - m_R^2 \, \frac{\omega}{k^2} \biggl[ 1 + \biggl( \frac{k}{2\omega} - \frac{\omega}{2k} \biggr) \biggl( \ln \frac{k + \omega}{k - \omega} - \ii \pi \biggr) \, \biggr]
    \\
	M_L & = - m_L^2 \, \frac{\omega}{k^2} \biggl[ 1 + \biggl( \frac{k}{2\omega} - \frac{\omega}{2k} \biggr) \biggl( \ln \frac{k + \omega}{k - \omega} - \ii \pi \biggr) \, \biggr]
    \com
}
in terms of the right- and left-chiral electron masses from \eref{eq:mRsq_mLsq}.
Since the fermions are massless, the two chiralities do not mix, and the inverse propagator block-diagonalizes
\be{\label{eq:fermion_dressed_momentum}
    S(K) = \frac{\ii \, \slashed{\hat{K}}}{\hat{K} \cdot \hat{K}}
    \com \qquad
	\hat{K}^\mu = \begin{cases}
    \bigl( 1 + C_R \bigr) K^\mu + M_R \, u^\mu & , \quad \text{$e_R/\bar{e}_R$ line} \\ 
    \bigl( 1 + C_L \bigr) K^\mu + M_L \, u^\mu & , \quad \text{$e_L/\bar{e}_L$ line} 
    \end{cases}
    \per
}

\paragraph{Extended HTL method.}
We extend the HTL method to the fermion propagators, which are enhanced in the soft limit.
Fermion exchange is internal only in the Compton and pair creation/annihilation channels: $e(P) + \gamma(K) \to \gamma(K') + e(P')$ and $e(P) + \bar{e}(\bar{P}) \to \gamma(K) + \gamma(K')$.  
Their squared matrix elements \pref{eq:Msq} separate as 
\bsa{eq:Msq_decomposition_2}{
    \tfrac{1}{e^4} |\mathcal{M}|^2_{\rm Comp}
    & = - \frac{4 t}{s} - \frac{4 s}{t} \\ 
    \tfrac{1}{e^4} |\mathcal{M}|^2_{\rm Pair}
    & = \frac{4 u}{t} + \frac{4 t}{u}
    \per
}
We implement the HTL method with these replacements in the fermion propagators \cite{Arnold:2003zc}: 
\bsa{eq:HTL_method_2}{
    \frac{s}{t}
    & \to
    \frac{- 4 \, \mathrm{Re} \bigl[ (P \cdot \hat{\mathcal{Q}}) (P' \cdot \hat{\mathcal{Q}}^*) \bigr] - u \, \hat{\mathcal{Q}} \cdot \hat{\mathcal{Q}}^*}
         {\bigl| \hat{\mathcal{Q}} \cdot \hat{\mathcal{Q}} \bigr|^2}
    \com & \mathcal{Q} & = P - K'
    \\
    \frac{u}{t}
    & \to
    \frac{+ 4 \, \mathrm{Re} \bigl[ (P \cdot \hat{\mathcal{Q}}) (\bar{P} \cdot \hat{\mathcal{Q}}^*) \bigr] - s \, \hat{\mathcal{Q}} \cdot \hat{\mathcal{Q}}^*}
         {\bigl| \hat{\mathcal{Q}} \cdot \hat{\mathcal{Q}} \bigr|^2}
    \com & \mathcal{Q} & = P - K
    \\
    \frac{t}{u}
    & \to
    \frac{+ 4 \, \mathrm{Re} \bigl[ (P \cdot \hat{\mathcal{Q}}) (\bar{P} \cdot \hat{\mathcal{Q}}^*) \bigr] - s \, \hat{\mathcal{Q}} \cdot \hat{\mathcal{Q}}^*}
         {\bigl| \hat{\mathcal{Q}} \cdot \hat{\mathcal{Q}} \bigr|^2}
    \com & \mathcal{Q} & = P - K'
	\com
}
along with the replacement from  \eref{eq:HTL_method} for the soft photon propagators, and the replacements from \eref{eq:SPS_method} in the remaining space-like photon propagators.  
Graphs with an $s$-channel exchange, like the first term in $\tfrac{1}{e^4} |\mathcal{M}|^2_{\rm Comp}$, are infrared-safe and require no dressing,.  
In each line, $\mathcal{Q}$ is the exchanged momentum of the free theory and $\hat{\mathcal{Q}}$ its dressed counterpart from \eref{eq:fermion_dressed_momentum}, evaluated with the thermal mass of the exchanged line's chirality at $\omega = \mathcal{Q} \cdot u$ and $k = \sqrt{\omega^2 - \mathcal{Q} \cdot \mathcal{Q}}$.
The complex conjugation and the real part are needed because $\hat{\mathcal{Q}}$ is complex.  
Setting $\Sigma = 0$ sends $\hat{\mathcal{Q}} \to \mathcal{Q}$ and recovers the left-hand sides exactly, using $s + t + u = 0$.
Unlike the photon case \pref{eq:htl_sps_limit}, \eref{eq:HTL_method_2} has no static pole shift limit.
Expanding the dressed momentum gives $\hat{\mathcal{Q}} \cdot \hat{\mathcal{Q}} = \mathcal{Q} \cdot \mathcal{Q} - 2 m_R^2 + O(m_R^4)$ (or $m_L^2$), independent of $\omega$ and $k$, so the propagator pole is displaced by the \emph{asymptotic} mass $2 m_R^2$ rather than the thermal mass $m_F^2$ appearing in \eref{eq:SPS_method}.
The numerators shift at the same order, however, and no constant displacement of $t$ reproduces the right-hand sides.

\subsection{Collision operator}
\label{sec:collision-operator}

The collision operator that appears in the Boltzmann equation \pref{eq:Boltz_eqn_general} is calculated as \cite{Arnold:2000dr}
\ba{\label{eq:collision_operator}
	(Cf)^A(\pvec_a, \xvec, t) & = 
	\frac{1}{N_\mathrm{ind}} 
	\frac{1}{g^A} 
	\frac{1}{2 E_a}
	\sum_{B, C, D} 
	\int \! \! \frac{\dd^3 \pvec_b}{(2\pi)^3} \frac{1}{2 E_b} 
	\int \! \! \frac{\dd^3 \pvec_1}{(2\pi)^3} \frac{1}{2 E_1}
	\int \! \! \frac{\dd^3 \pvec_2}{(2\pi)^3} \frac{1}{2 E_2}
	\\ & \qquad \times 
	\underline{|\mathcal{M}_{AB \to CD}|^2} 
	(2\pi)^4 \, \delta(E_a + E_b - E_1 - E_2) \, \delta^3(\pvec_a + \pvec_b - \pvec_1 - \pvec_2)
	\nonumber \\ & \qquad \times 
	\Bigl\{ 
	f^A(\pvec_a, \xvec, t) \, f^B(\pvec_b, \xvec, t) \bigl[ 1 + \qs^C f^C(\pvec_1, \xvec, t) \bigr] \bigl[ 1 + \qs^D f^D(\pvec_2, \xvec, t) \bigr] 
	\nonumber \\ & \qquad \qquad 
	- f^C(\pvec_1, \xvec, t) \, f^D(\pvec_2, \xvec, t) \bigl[ 1 + \qs^A f^A(\pvec_a, \xvec, t) \bigr] \bigl[ 1 + \qs^B f^B(\pvec_b, \xvec, t) \bigr] 
	\Bigr\}. 
	\nonumber
}
Let us explain the various factors: 
\begin{itemize}
	\item  Here we have introduced the indistinguishability factor $N_\mathrm{ind}$.  For these 2-to-2 scatterings, $N_\mathrm{ind} = 1$ if the two recoiling particles are different species (\ie{}, $C \neq D$), and $N_\mathrm{ind} = 2$ if they are the same species (\ie{}, $C=D$).   
	\item  Here we have introduced the helicity weight $g^A$ from \eref{eq:charges}.  For the fermion species $g^A = 1$ and for the photon $g^\gamma = 2$.  The distribution function $f^A$ describes a single helicity state, but $\underline{|\mathcal{M}_{AB \to CD}|^2}$ is summed over the helicities of all external photons, including particle $A$ itself when $A = \gamma$.  The factor $1/g^A$ converts this sum into an average over the helicities of particle $A$. 
	\item  The collision operator includes a sum over the species of the second incident particle (\ie{}, $B$), and over the species of both recoiling particles (\ie{}, $C$ and $D$).  
	\item  Expressions for the Lorentz-invariant photon-helicity-summed squared matrix elements $\underline{|\mathcal{M}_{AB \to CD}|^2}$ are provided in \eref{eq:Msq}, and they are adapted to account for thermal effects, described in \sref{sec:thermal}. 
	\item  The $\qs^s = \pm$ symbols enforce Bose enhancement ($+$ for bosons) and Pauli blocking ($-$ for fermions).  
\end{itemize}

\subsection{Linearized collision operator}
\label{sec:linearized-collision-operator}

The operator that appears in the linearized Boltzmann equation \pref{eq:Boltz_eqn_chi} is calculated as \cite{Arnold:2000dr}
\ba{\label{eq:Cchi}
	(C\chi)^A(|\pvec_a|) 
	& = \frac{1}{N_\mathrm{ind}} \frac{1}{g^A} 
	\frac{1}{2|\pvec_a|} 
	\sum_{B,C,D} 
	\int \! \! \frac{\dd^3 \pvec_b}{(2\pi)^3} \frac{1}{2|\pvec_b|} 
	\int \! \frac{\dd^2 \Omega^\ast}{32 \pi^2} 
	\\ & \qquad \times 
	\underline{|\mathcal{M}_{AB\to CD}|^2} 
	\hat{f}^A(|\pvec_a|) \, \hat{f}^B(|\pvec_b|) \bigl[ 1 + \qs^C \hat{f}^C(|\pvec_1|) \bigr] \bigl[ 1 + \qs^D \hat{f}^D(|\pvec_2|) \bigr] 
	\nonumber \\ & \qquad \times 
	\Bigl[ \chi^A(|\pvec_a|) + \cos\theta_{ab} \chi^B(|\pvec_b|) - \cos\theta_{a1} \chi^C(|\pvec_1|) - \cos\theta_{a2} \chi^D(|\pvec_2|) \Bigr] 
	\nonumber \\ & \qquad 
	\text{where $\pvec_2 = \pvec_a + \pvec_b - \pvec_1$ and $|\pvec_2| = |\pvec_a| + |\pvec_b| - |\pvec_1|$}
	\nonumber \com
}
where $\hat{f}^s(p)$ is defined in \eref{eq:ft_def}.  
This expression is derived from \eref{eq:collision_operator} via: 
\ba{\label{eq:Cchi_derive}
	(C\chi)^A(|\pvec_a|) 
	& = - \frac{T^2}{\Evec \cdot \phat_a} (Cf)^A(\pvec_a) \quad \text{at $O(\epsilon^1)$} \\ 
	& = \frac{1}{N_\mathrm{ind}} \frac{1}{g^A} 
	\frac{1}{2|\pvec_a|} 
	\sum_{B,C,D} 
	\int \! \! \frac{\dd^3 \pvec_b}{(2\pi)^3} \frac{1}{2|\pvec_b|} 
	\int \! \! \frac{\dd^3 \pvec_1}{(2\pi)^3} \frac{1}{2|\pvec_1|} 
	\int \! \! \frac{\dd^3 \pvec_2}{(2\pi)^3} \frac{1}{2|\pvec_2|} 
	\nonumber \\ & \qquad \times 
	\underline{|\mathcal{M}_{AB\to CD}|^2} 
	(2\pi)^4 \, \delta(|\pvec_a| + |\pvec_b| - |\pvec_1| - |\pvec_2|) \delta^3(\pvec_a + \pvec_b - \pvec_1 - \pvec_2)
	\nonumber \\ & \qquad \times 
	\hat{f}^A(|\pvec_a|) \, \hat{f}^B(|\pvec_b|) \bigl[ 1 + \qs^C \hat{f}^C(|\pvec_1|) \bigr] \bigl[ 1 + \qs^D \hat{f}^D(|\pvec_2|) \bigr] 
	\nonumber \\ & \qquad \times 
	\biggl[ \chi^A(|\pvec_a|) + \frac{\cos \theta_{Eb}}{\cos \theta_{Ea}} \chi^B(|\pvec_b|) - \frac{\cos \theta_{E1}}{\cos \theta_{Ea}} \chi^C(|\pvec_1|) - \frac{\cos \theta_{E2}}{\cos \theta_{Ea}} \chi^D(|\pvec_2|) \biggr] 
	\per \nonumber 
}
From this expression to the one above, the factors consisting of cosine ratios simplify after integration thanks to a trigonometric identity.  
To see this, take $\pvec_a = \hat{\mathbf{z}}$ as the polar direction in spherical coordinates.  
Note that $\cos \theta_{Ea} = \Evec \cdot \phat_a / |\Evec|$, and similarly for $\theta_{Eb}$, $\theta_{E1}$, and $\theta_{E2}$.  
Then the identity is $\cos\theta_{Eb} / \cos\theta_{Ea} = \cos\theta_{ab} + \tan\theta_E \sin\theta_{ab} \cos\phi_b$ where $\theta_E$ is the polar angle for $\Evec$ and $\phi_b$ is the azimuthal angle for $\pvec_b$.  The azimuthal angle $\phi_b$ only appears here in the integrand, so integrating it from $0$ to $2\pi$ kills the second term and just leaves $\cos\theta_{ab}$.

\section{Numerical method}
\label{app:numerical}

\paragraph{Overview.}
This section describes the numerical methods that the code uses to solve the linearized Boltzmann equation subject to the Landau constraint.  

\paragraph{Basis functions.}
We adopt the Galerkin method of weighted residuals in order to find a set of $5$ functions $\chi^s(p)$ that solve the linearized Boltzmann equation \pref{eq:Boltz_eqn_chi} and satisfy the Landau constraint \pref{eq:dJV_dJA_dT_constraints_chi}.  
We suppose that the functions $\chi^s(p)$ can be decomposed onto a set of $5N$ functions $\phi_n^s(p)$ (for $n = 1, \cdots, N$), which we call basis functions.  
The decomposition is written as 
\ba{\label{eq:basis_funcs}
	\chi^s(p) = \sum_{n=1}^{N} a_n^s \, \phi_n^s(p) 
	\com
}
which introduces the $5N$ real-valued coefficients $a_n^s$.  
We choose the basis functions to be 
\ba{\label{eq:basis_functions}
	\phi_n^s(p) = \frac{p}{\Lambda^s} \, \mathrm{L}_{n-1} \! \bigl( p / \Lambda^s \bigr) \, \ee^{-p / 2\Lambda^s}
	\quad \text{where} \quad 
	\Lambda^s = T + \max(\mu^s,0)
	\com
}
and where $\mathrm L_k$ is the Laguerre polynomial of degree $k$.
None of the individual basis functions $\phi_n^s(p)$ solves the linearized Boltzmann equation, nor satisfies the Landau constraint.  

For the numerical results presented in the main text's figures, we take $N=10$ basis functions, and we re-solve in the nested $N=8$ sub-basis on the same quadrature to form $\Delta\sigma_\mathrm{basis} = |\sigma(10)-\sigma(8)|$, which measures the basis-truncation component of our numerical error.
The fractional basis error is below $0.03\%$ for $|\mu|/T < 1$ and below $0.2\%$ over the rest of the range, rising to $2\%$ at a single point in the transition region $|\mu|/T \approx 50$–$500$.
At the largest $|\mu|/T$ we show it falls below $0.01\%$: the pseudo-inverse \pref{eq:pseudo_inverse} resolves only $\approx 1$–$5$ of the $5N$ directions there, and the basis functions added in going from $N=8$ to $N=10$ fall into the unresolved subspace, so $\sigma$ is insensitive to $N$.
The quadrature error dominates the error budget almost everywhere (see below).  

\paragraph{Quadrature.} 
The collision integrals are evaluated by deterministic tensor-product quadrature, with Gauss–Laguerre or banded Gauss–Legendre nodes for the radial momenta and Gauss–Legendre nodes for the angular variables and for the momentum and energy transfers: $32 \times 48 \times 42 \times 63 \times 12 \sim 50$ million nodes in total.  
To assess the resulting discretization error, we re-solve every point on a second, coarser grid in which all of the node counts are reduced together ($24 \times 32 \times 30 \times 45 \times 8$), and we take $\Delta\sigma_\mathrm{quad}$ to be the difference between the two solves.  
The error bars in the figures combine $\Delta\sigma_\mathrm{quad}$ with $\Delta\sigma_\mathrm{quad}$ in quadrature.
The former dominates almost everywhere, and since a further refinement can move $\sigma$ by more than the bar, the bars indicate the size of the numerical error rather than bound it. 

\paragraph{Galerkin method.}
Substituting the basis function decomposition \pref{eq:basis_funcs} into the linearized Boltzmann equation \pref{eq:Boltz_eqn_chi} and the Landau constraint \pref{eq:dJV_dJA_dT_constraints_chi} leads to 
\bsa{eq:Galerkin_method}{
	& \mathcal{S} = \mathcal{A} \cdot \mathcal{C} && \text{(linearized Boltzmann eqn.)} \\ 
	& \mathcal{A} \cdot \mathcal{P} = 0 && \text{(Landau constraint)} 
	\com
}
where we've also integrated \eref{eq:Boltz_eqn_chi} against the basis functions $\phi_n^s(p)$, and we've defined 
\bsa{}{
	\mathcal{A}_{(s,n)} & = a_n^s \\ 
	\mathcal{S}_{(s,n)} & = g^s \! \int_0^\infty \! \dd p \, \frac{p^2}{2\pi^2} \, S^s(p) \, \phi_n^s(p) \\ 
	\mathcal{C}_{(r,m),(s,n)} & = g^s \! \int_0^\infty \! \dd p \, \frac{p^2}{2\pi^2} \, (C[\phi_m^r])^s(p) \, \phi_n^s(p) \\ 
	\mathcal{P}_{(s,n)} & = g^s \! \int_0^\infty \! \dd p \, \frac{p^2}{2\pi^2} \, p w^s(p) \, \phi_n^s(p) 
	\per
}
Here we interpret the $5N$ coefficients $a_n^s$ as entries in a $5N$-dimensional vector $\mathcal{A}_{(s,n)} = a_n^s$, and the inner product (\ie{}, $\cdot$) is shorthand for $\sum_{(s,n)}$.  
The quantity denoted as $(C[\phi_m^r])^s(p)$ is calculated by evaluating \eref{eq:Cchi} with the replacement $\chi^\circ \to \phi_m^\circ$ for species $\circ=r$ and the replacement $\chi^\circ \to 0$ for $\circ \neq r$.  
The matrix is symmetric $\mathcal{C}_{(r,m),(s,n)} = \mathcal{C}_{(s,n),(r,m)}$ and thus $\mathcal{A} \cdot \mathcal{C} = \mathcal{C} \cdot \mathcal{A}$.  
We can express the conductivities \pref{eq:sigma_from_chi} using this linear algebra notation as 
\bsa{eq:Sigma_def}{
	\sigma_V & = \mathcal{A} \cdot \Sigma_V 
	\qquad \text{where} \qquad 
	\Sigma_{V,(s,n)} = - \frac{1}{3T^2} g^s q_V^s \! \int_0^\infty \! \dd p \, \frac{p^2}{2\pi^2} \, w^s(p) \, \phi_n^s(p) \\ 
	\sigma_A & = \mathcal{A} \cdot \Sigma_A 
	\qquad \text{where} \qquad 
	\Sigma_{A,(s,n)} = - \frac{1}{3T^2} g^s q_A^s \! \int_0^\infty \! \dd p \, \frac{p^2}{2\pi^2} \, w^s(p) \, \phi_n^s(p) 
	\per
}
Since \eref{eq:Boltz_eqn_chi} gives the source to be $S^s(p) = e T (q_V^s - \acc \, p/T) \, w^s(p)$ it follows that 
\ba{
	\mathcal{S}_{(s,n)} 
	& = - 3 e T^3 \, \Sigma_{V,(s,n)} - e \acc \, \mathcal{P}_{(s,n)} 
	\per 
}
Combining this with the Landau constraint and the Boltzmann equation leads to 
\ba{
	\sigma_V & = - \frac{1}{3 e T^3} \, \mathcal{A} \cdot \mathcal{C} \cdot \mathcal{A} 
\per
}
Notice that the explicit dependence on the acceleration parameter $\acc$ has dropped out.  

\paragraph{Solving the constrained problem.}  
Now the problem of solving the linearized Boltzmann equation has been reframed as the problem of solving the constrained linear algebra problem \pref{eq:Galerkin_method}.  
The code implements two different approaches for solving this system.  
The second approach was used to generate the results that appear in the figures, and the first approach was developed as a cross-check. 

\paragraph{Approach \#1 -- Direct inversion.}
The collision matrix is invertible for any finite $N$, because the zero mode \pref{eq:zero_mode} is not in the span of our chosen basis functions \pref{eq:basis_functions}.  
So the solution of the linearized Boltzmann equation is formally $\mathcal{A} = \mathcal{S} \cdot \mathcal{C}^{-1}$. 
However, this solution does not respect the Landau constraint $\mathcal{A} \cdot \mathcal{P} = 0$, since $\mathcal{S} \cdot \mathcal{C}^{-1} \cdot \mathcal{P}$ does not vanish in general.  
The trouble is that by transforming the integro-differential equations into a linear algebra problem, the latter is over-constrained: one cannot find a $5N$-dimensional vector $\mathcal{A}$ that simultaneously obeys both the $5N$ linearized Boltzmann equations $\mathcal{S} = \mathcal{A} \cdot \mathcal{C}$ and the $1$ Landau constraint $\mathcal{A} \cdot \mathcal{P} = 0$.  
It is worth emphasizing that the original problem was not over-constrained: if $\chi^s(p)$ solves the linearized Boltzmann equation $S^s(p) = (C\chi)^s(p)$, then so too does $\chi^s(p) + \Upsilon p$, which means that the linearized Boltzmann equation leaves one parameter (\ie{}, $\kappa$) undetermined, and the Landau constraint supplies the missing condition, fixing $\kappa$.  
In order to salvage the linear algebra problem, we don't want to give up on the Landau constraint (since it defines the frame, which implicitly defines the conductivities).  
Instead, we weaken the matrix form of the linearized Boltzmann equation: rather than imposing $\mathcal{S} - \mathcal{A} \cdot \mathcal{C} = 0$, we instead impose $\mathcal{S} - \mathcal{A} \cdot \mathcal{C} \propto \mathcal{P}$.  
This equation says that $\mathcal{A}$ is a solution of the linearized Boltzmann equation in the $(5N-1)$-dimensional subspace that's orthogonal to $\mathcal{P}$.  
This weakened form of the matrix equation is in the spirit of the original differential equation, which was unable to provide any information about $\chi^s(p) \propto p$.  
In practice, we solve the constrained system with the aid of a Lagrange multiplier $\lambda$, such that the equations are 
\ba{
	\mathcal{S} = \mathcal{A} \cdot \mathcal{C} + \lambda \mathcal{P} 
	\qquad \text{and} \qquad 
	\mathcal{A} \cdot \mathcal{P} = 0 
	\per
}
The solution is 
\ba{
	\mathcal{A} = \bigl( \mathcal{S} - \lambda \, \mathcal{P} \bigr) \cdot \mathcal{C}^{-1} 
	\qquad \text{and} \qquad 
	\lambda = \frac{\mathcal{S} \cdot \mathcal{C}^{-1} \cdot \mathcal{P}}{\mathcal{P} \cdot \mathcal{C}^{-1} \cdot \mathcal{P}} 
	\per
}
After solving for the $5N$ components of $\mathcal{A}$ as well as $\lambda$, the conductivities are calculated as 
\bsa{}{
	\sigma_V 
	& = \bigl( \mathcal{S} - \lambda \, \mathcal{P} \bigr) \cdot \mathcal{C}^{-1} \cdot \Sigma_V 
	= \biggl( \mathcal{S} - \frac{\mathcal{S} \cdot \mathcal{C}^{-1} \cdot \mathcal{P}}{\mathcal{P} \cdot \mathcal{C}^{-1} \cdot \mathcal{P}} \, \mathcal{P} \biggr) \cdot \mathcal{C}^{-1} \cdot \Sigma_V 
	\\ 
	\sigma_A 
	& = \bigl( \mathcal{S} - \lambda \, \mathcal{P} \bigr) \cdot \mathcal{C}^{-1} \cdot \Sigma_A 
	= \biggl( \mathcal{S} - \frac{\mathcal{S} \cdot \mathcal{C}^{-1} \cdot \mathcal{P}}{\mathcal{P} \cdot \mathcal{C}^{-1} \cdot \mathcal{P}} \, \mathcal{P} \biggr) \cdot \mathcal{C}^{-1} \cdot \Sigma_A 
	\per
}

\paragraph{Approach \#2 -- Deflation.}
One shortcoming of the first approach is that it suffers from numerical instability.  
We remarked that the collision operator $(C\chi)^s$ has a zero mode, but nevertheless the $5N$-by-$5N$ collision matrix $\mathcal{C}$ is invertible, because the zero mode is (thankfully) not in the span of the chosen basis functions.  
However, as $N \to \infty$, the larger set of basis functions provides a closer approximation to the zero mode, and $\mathcal{C}$ develops an eigenvector with an increasingly tiny eigenvalue.  
As a result, $\mathcal{C}^{-1}$ is numerically unstable, meaning that adding a small random offset to $\mathcal{S}$ and $\mathcal{P}$ can lead to an order-one change in the conductivities.  

The numerical instability may be avoided using deflation.  
We first isolate the constrained direction in the $5N$-dimensional vector space; we extract it from the linear algebra problem, leaving behind a $(5N-1)$-dimensional subspace in which the constraint is satisfied by construction; we perform a matrix (pseudo-)inversion in this subspace, and then we calculate the conductivity.  
In order to isolate the constrained direction, we use Householder reflection.  
First define $\hat{\mathcal{P}} = \mathcal{P} / \sqrt{\mathcal{P} \cdot \mathcal{P}}$ to be a unit vector pointing in the direction of the zero mode $\mathcal{P}$.  
Then construct the vector $\vvec = \hat{\mathcal{P}} + \mathrm{s} \, \hat{\mathbf{e}}_1$ where $\mathrm{s} = \mathrm{sign}(\hat{\mathcal{P}} \cdot \hat{\mathbf{e}}_1)$ and where $\hat{\textbf{e}}_1 = (1, 0, 0, \cdots 0)$ is a $5N$-dimensional unit vector.  
Then construct the reflection matrix 
\ba{
	H = \mathbf{1} - 2 \frac{\vvec \vvec^\textsf{T}}{\vvec \cdot \vvec} 
	\com
}
which is symmetric ($H^\textsf{T} = H$), orthogonal ($H^\textsf{T} = H^{-1}$), and not special ($\mathrm{det}\, H = -1$).  
This matrix is defined such that $H \hat{\mathcal{P}} = - \mathrm{s} \, \hat{\mathbf{e}}_1$.  
When the angle between $\hat{\mathcal{P}}$ and $\hat{\mathbf{e}}_1$ is below $90^\circ$, then $\mathrm{s} = +1$ and $\vvec$ points directly between $\hat{\mathcal{P}}$ and $\hat{\mathbf{e}}_1$.  
The matrix $H$ is a reflection through the plane that's normal to $\vvec$.  
In this way, $\hat{\mathbf{P}}$ is reflected into $- \hat{\mathbf{e}}_1$.  
The advantage of the reflection is that it isolates the zero mode direction and it defines a $(5N-1)$-dimensional subspace, 
\ba{
	\mathcal{S}^\prime = \mathcal{A}^\prime \cdot \mathcal{C}^\prime 
	\ , \qquad 
	\mathcal{S}^\prime = [H \cdot \mathcal{S}]_{i \geq 2} 
	\ , \qquad 
	\mathcal{A} = H \cdot (0, \, \mathcal{A}^\prime) 
	\ , \qquad 
	\mathcal{C}^\prime = [ H \cdot \mathcal{C} \cdot H ]_{i,j \geq 2} 
	\com
}
which is obtained by simply discarding the first row and column of the vectors and matrices.  
The Landau constraint $\mathcal{A} \cdot \mathcal{P} = 0$ is satisfied by construction: 
\ba{
	\mathcal{A} \cdot \mathcal{P} 
	= \bigl( (0, \, \mathcal{A}^\prime) \cdot H \bigr) \cdot \bigl( - \mathrm{s} \, |\mathcal{P}| \, H \cdot \hat{\mathbf{e}}_1 \bigr) 
	= - \mathrm{s} \, |\mathcal{P}| \ (0, \, \mathcal{A}^\prime) \cdot \hat{\mathbf{e}}_1 
	= 0 
	\per
}
The deflated system is solved while avoiding the numerical instability that had impacted the direct inversion approach.  
This is done by diagonalizing the deflated collision matrix, 
\ba{
	\mathcal{C}^\prime = \sum_i \lambda_i \wvec_i \wvec_i^\mathsf{T} 
	\com
}
and by constructing its pseudo-inverse 
\ba{\label{eq:pseudo_inverse}
	(\mathcal{C}^\prime)^+ 
	= \sum_i \Theta \bigl( |\lambda_i| - \varepsilon_\mathrm{cut} \, \lambda_\mathrm{max} \bigr) \,\frac{\wvec_i \wvec_i^\mathsf{T}}{\lambda_i} 
	\per
}
To boost the numerical stability, the pseudo-inverse discards eigenvalues that fall below a threshold set by $\lambda_\mathrm{max} \equiv \max_j|\lambda_j|$ and $\varepsilon_\mathrm{cut} = 10^{-6}$.  
There are two reasons why tiny eigenvalues arise, and in both cases removing these modes does not impact the conductivity (besides increasing numerical stability).  
First, in the parameter regime where $\mu^s < 0$ and $|\mu^s| \gg T$ the Fermi-Dirac factor leads to a strong suppression $\propto \ee^{-|\mu^s|/T}$.  
These species are effectively unoccupied, so they play no role in the conductivity calculation.  
Second, over the region where $w^s(p)$ is appreciable, the basis functions \pref{eq:basis_functions} are smooth and become numerically linearly dependent, so the nominal $5N$ trial directions are not all independent and the span is effectively smaller.  
Nevertheless, we have checked that the conductivity is insensitive to the threshold $\varepsilon_\mathrm{cut}$.  
The solution is then $\mathcal{A}^\prime = \mathcal{S} \cdot (\mathcal{C}^\prime)^+$.  
Finally, the conductivities are calculated from a modified form of \eref{eq:Sigma_def}:
\bsa{}{
	\sigma_V & = \mathcal{A}^\prime \cdot \Sigma_V^\prime 
	\qquad \text{where} \qquad 
	\Sigma_V^\prime = [H \cdot \Sigma_V]_{i \geq 2} \\ 
	\sigma_A & = \mathcal{A}^\prime \cdot \Sigma_A^\prime 
	\qquad \text{where} \qquad 
	\Sigma_A^\prime = [H \cdot \Sigma_A]_{i \geq 2} 
	\per
}

\section{Empirical fitting functions}
\label{app:fits}

This appendix collects the empirical fitting functions quoted in \sref{sec:numerical}. 
We give a fit for each of the three thermal prescriptions compared in \sref{sec:thermal}: the static pole shift of \eref{eq:SPS_method} (SPS), the hard-thermal-loop photon propagator of \eref{eq:HTL_method} with undressed fermions (HTL-$\gamma$), and the HTL photon and electron propagators together (HTL-$\gamma/e$).
Throughout we work in units with $T = 1$; we quote the vector charge conductivity $\sigma_V = \sigma_\mathrm{em}/(-e)$ in the sign convention of \sref{sec:conductivities}, in which $\sigma_V < 0$, and all three fits are evaluated at the physical coupling $e \approx 0.303$ except in \eref{eq:sigmaV_vs_e_empirical}, where $e$ is the variable.

\subsection{Vector charge conductivity versus electromagnetic coupling}

At vanishing chemical potential, the numerical results of \fref{fig:sigmaV_vs_e} are described by
\ba{\label{eq:sigmaV_vs_e_empirical}
	\sigma_V \bigr|_{\mu_V = \mu_A = 0}
    = - \frac{C \, T}{e^3 \bigl( \ln e^{-1} + H \bigr)}
	\qquad \text{with} \qquad
	C & = 15.6964
	\\
	\qquad \text{and} \qquad
	H & = \begin{cases}
    1.2748545 & , \quad \text{SPS} \\
    1.5751186 & , \quad \text{HTL-}\gamma \\
    1.3576286 & , \quad \text{HTL-}\gamma/e
    \end{cases}
	\com \nonumber
}
where $C$ is pinned to the leading-log coefficient of \eref{eq:AMY1_sigV} and is therefore not a fitted quantity: each column of \eref{eq:sigmaV_vs_e_empirical} is a one-parameter fit.
The deviations are $6.55\%$ maximum and $1.73\%$ rms over $26$ points for SPS, $2.71\%$ and $1.29\%$ over $8$ points for HTL-$\gamma$, and $3.44\%$ and $1.67\%$ over $11$ points for HTL-$\gamma/e$.

\subsection{Vector charge conductivity versus chiral chemical potential}

Along the $\mu_V = 0$ axis of \fref{fig:sigmaV_vs_muA}, the numerical results are described by
\ba{\label{eq:sigmaV_vs_muA_empirical}
    \sigma_V \bigr|_{\mu_V = 0,\,e \approx 0.303}
    = \sigma_0 \prod_{i=1}^{4}
	\biggl( 1 + \frac{\mu_A^2}{\mu_i^2} \biggr)^{\!\!a_i}
    \com
}
with the parameters of \tref{tab:fit_muA}.
For each fitting function we impose $3$ constraints on the $9$ parameters, and we fit the remaining $6$ parameters.  
We require each fitting function to exactly reproduce its numerical computation's amplitude $\sigma_V$ and curvature $\tfrac{\dd^2}{\dd \mu_A^2} \sigma_V$ at $\mu_A = 0$.  
We also restrict the sum of exponents to reproduce the large-$\mu_A$ power of the relaxation time approximation \pref{eq:sigmaV_RTA_large_mu}. 
Expanding for small $\mu_A$ gives 
\bes{
    & \sigma_V \bigr|_{\mu_V = 0,\,e \approx 0.303}
    \approx - \frac{T}{e^3 \bigl( \ln e^{-1} + H \bigr)} \biggl[ 
    c_0
    + c_2 \, \frac{\mu_A^2}{T^2} 
    + O(\mu_A^4/T^4) 
    \biggr] 
    \\
    & \hspace{3.1cm} \text{with} \qquad
    \bigl( c_0 , \, c_2 \bigr) = \begin{cases}
    \bigl( 15.9312 ,\ 7.1717 \bigr) & , \quad \text{SPS} \\
    \bigl( 15.8592 ,\ 6.7088 \bigr) & , \quad \text{HTL-}\gamma \\
    \bigl( 15.9265 ,\ 6.1746 \bigr) & , \quad \text{HTL-}\gamma/e
    \end{cases}
    \per
}
The quadratic truncation reproduces the numerical results to better than $0.2\%$ for $|\mu_A|/T \leq 0.5$ and to $2.1\%$ at $|\mu_A|/T = 1$. 

\begin{table}[p]
\centering
\begin{tabular}{l r r r}
\toprule
 & SPS & HTL-$\gamma$ & HTL-$\gamma/e$ \\
\midrule
$\sigma_0/T$          & $-232.3176$ & $-206.1961$ & $-224.7171$ \\
$\mu_1/T$             & $1.231707$  & $1.199163$  & $1.223920$  \\
$\mu_2/T$             & $5.649296$  & $4.633889$  & $4.730354$  \\
$\mu_3/T$             & $50.08648$  & $27.00245$  & $32.38004$  \\
$\mu_4/T$             & $212.0453$  & $11166.81$  & $10660.45$  \\
$a_1$                 & $0.651522$  & $0.563675$  & $0.532505$  \\
$a_2$                 & $0.659049$  & $0.662299$  & $0.718264$  \\
$a_3$                 & $0.160228$  & $0.139595$  & $0.115328$  \\
$a_4$                 & $0.029200$  & $-0.032236$ & $-0.032764$ \\
\midrule
$\sum_i a_i$                   & $3/2$      & $4/3$      & $4/3$      \\
$\sigma_0 \sum_i a_i/\mu_i^2$  & $104.5817$ & $87.2256$  & $87.1209$  \\
\midrule
maximum deviation     & $0.45\%$   & $0.57\%$   & $0.60\%$   \\
rms deviation         & $0.17\%$   & $0.25\%$   & $0.27\%$   \\
points                & $26$       & $12$       & $17$       \\
\bottomrule
\end{tabular}
\caption{\label{tab:fit_muA}
Parameters of the empirical fitting function \pref{eq:sigmaV_vs_muA_empirical}.  
}
\end{table}

\subsection{Vector charge conductivity versus vector chemical potential}

Along the $\mu_A = 0$ axis of \fref{fig:sigmaV_vs_muV}, the numerical results are described by
\ba{\label{eq:sigmaV_vs_muV_empirical}
    \sigma_V \bigr|_{\mu_A = 0,\,e \approx 0.303}
    = \sigma_0 \prod_{i=1}^{4}
	\biggl( 1 + \frac{\mu_V^2}{\mu_i^2} \biggr)^{\!\!a_i}
    \com
}
with the parameters of \tref{tab:fit_muV}.
For each fitting function we impose $4$ constraints on the $9$ parameters, and we fit the remaining $5$ parameters.  
We require each fitting function to exactly reproduce its numerical computation's amplitude $\sigma_V$ and curvature $\tfrac{\dd^2}{\dd \mu_V^2} \sigma_V$ at $\mu_V = 0$.  
We also restrict the sum of exponents to reproduce the large-$\mu_V$ power of the relaxation time approximation \pref{eq:sigmaV_RTA_large_mu}, and we fix the coefficient of that power to the same approximation's amplitude. 
Expanding for small $\mu_V$ gives 
\bes{
    & \sigma_V \bigr|_{\mu_A = 0,\,e \approx 0.303}
    \approx - \frac{T}{e^3 \bigl( \ln e^{-1} + H \bigr)} \biggl[ 
    c_0
    + c_2 \, \frac{\mu_V^2}{T^2} 
    + O(\mu_V^4/T^4) 
    \biggr] 
    \\
    & \hspace{3.1cm} \text{with} \qquad
    \bigl( c_0 , \, c_2 \bigr) = \begin{cases}
    \bigl( 15.9311 ,\ -2.4565 \bigr) & , \quad \text{SPS} \\
    \bigl( 15.8595 ,\ -2.1845 \bigr) & , \quad \text{HTL-}\gamma \\
    \bigl( 15.9268 ,\ -1.9134 \bigr) & , \quad \text{HTL-}\gamma/e
    \end{cases}
    \per
}
The quadratic truncation reproduces the numerical results to better than $0.2\%$ for $|\mu_V|/T \leq 0.5$ and to $2.0\%$ at $|\mu_V|/T = 1$.

\begin{table}[p]
\centering
\begin{tabular}{l r r r}
\toprule
 & SPS & HTL-$\gamma$ & HTL-$\gamma/e$ \\
\midrule
$\sigma_0/T$          & $-232.3167$ & $-206.1998$ & $-224.7215$ \\
$\mu_1/T$             & $1.46287$   & $1.58027$   & $2.85682$   \\
$\mu_2/T$             & $12.7990$   & $19.4921$   & $6.32746$   \\
$\mu_3/T$             & $98.1865$   & $89.6849$   & $10.6305$   \\
$\mu_4/T$             & $1068.44$   & $7727.63$   & $40.7409$   \\
$a_1$                 & $-0.327847$ & $-0.342125$ & $-1.481238$ \\
$a_2$                 & $-0.176539$ & $-0.313787$ & $3.651740$  \\
$a_3$                 & $0.808403$  & $0.682232$  & $-3.461641$ \\
$a_4$                 & $0.195983$  & $-0.026320$ & $1.291139$  \\
\midrule
$\sum_i a_i$                      & $1/2$       & $0$         & $0$         \\
$\sigma_0 \sum_i a_i/\mu_i^2$     & $-35.8218$  & $-28.4021$  & $-26.9975$  \\
$\sigma_0 \prod_i \mu_i^{-2a_i}$  & $0.0286680$ & $6.30962$   & $6.30962$   \\
\midrule
maximum deviation     & $22.22\%$   & $23.27\%$   & $14.96\%$   \\
rms deviation         & $7.56\%$    & $7.87\%$    & $7.27\%$    \\
points                & $38$        & $26$        & $28$        \\
\bottomrule
\end{tabular}
\caption{\label{tab:fit_muV}
Parameters of the empirical fitting function \pref{eq:sigmaV_vs_muV_empirical}.
}
\end{table}

\end{appendix}


\bibliographystyle{JHEP}
\bibliography{refs}

\end{document}